\documentclass[a4paper,11pt]{article}
\pdfoutput=1 
\usepackage{jcappub}
\usepackage{amsmath}
\usepackage{mathrsfs} 
\usepackage{amsfonts}
\usepackage{amssymb}
\usepackage{amsthm}
\usepackage{mathtools}
\usepackage{graphicx}
\usepackage{latexsym}
\usepackage{xspace}
\usepackage{hyperref} 
\usepackage{bm}
\usepackage{relsize}
\usepackage[normalem]{ulem}

\usepackage{tabularx}
\usepackage{multirow}
\usepackage{amssymb}
\usepackage{lscape}
\usepackage[most]{tcolorbox}
\usepackage{braket}
\usepackage{comment}
\usepackage[utf8]{inputenc}
\usepackage[english]{babel}
\usepackage{slashed}
\usepackage{empheq}
\usepackage[makeroom]{cancel}
\newcolumntype{P}[1]{>{\centering\arraybackslash}p{#1}}

\newcommand{\bfx}{{\mathbf{x}}}
\newcommand{\bfk}{{\mathbf{k}}}

\usepackage{floatrow}
\usepackage{graphicx}
\usepackage[label font=bf,labelformat=simple]{subfig}
\usepackage{upgreek}

\usepackage[margin=1in,includefoot]{geometry}
\usepackage{xfrac} 
\usepackage{tikz-feynman}
\usepackage{tikz}	
\tikzfeynmanset{compat=1.0.0}
\usetikzlibrary{arrows.meta,decorations.markings}

\allowdisplaybreaks

\makeatletter
\gdef\@fpheader{}
\g@addto@macro\bfseries{\boldmath}
\makeatother

\makeatletter
\DeclareRobustCommand*\uell{{\mathpalette\@uell\relax}}
\newcommand*\@uell[2]{
\setbox0=\hbox{#1\ell#1\ell}
\setbox1=\hbox{\rotatebox{10}{#1\ell#1\ell}}
\dimen0=\wd0 \advance\dimen0 by -\wd1 \divide\dimen0 by 2
\mathord{\lower 0.1ex \hbox{\kern\dimen0\unhbox1\kern\dimen0}}
}

\def\bfk{\textbf{k}}

\usepackage{colortbl}
\definecolor{summersky}{cmyk}{0.71,0.33,0,0.5}
\definecolor{flamingo}{cmyk}{0,0.51,0.71,0.5}
\definecolor{rp}{cmyk}{0.2, 1, 0.6, 0}
\definecolor{pacificblue}{cmyk}{0.95,0.3,0, 0.5}
\definecolor{gray60}{cmyk}{0.4,0.4,0,0.8}

\newcommand{\bfAT}{\mathbf{A}_T}

\newcommand{\ct}{c_T}
\newcommand{\cts}{c_T^2}

\newcommand{\Tr}{\mathrm{Tr}}

\newcommand{\dd}{\mathrm{d}}

\newcommand{\beq}{\begin{equation}}
	\newcommand{\eeq}{\end{equation}}
\newcommand{\bea}{\begin{equation}\begin{aligned}}
		\newcommand{\eea}{\end{aligned}\end{equation}}

\newlength{\wsingfig}
\newlength{\wdblefig}
\newlength{\wquadfig}
\newlength{\wtriplefig}
\newcommand{\Eq}[1]{Eq.~(\ref{#1})}
\newcommand{\Eqs}[1]{Eqs.~(\ref{#1})}
\newcommand{\Fig}[1]{Fig.~{\ref{#1}}}

\newcommand{\Sec}[1]{Sec.~\ref{#1}}

\usepackage{dsfont}

\subheader{}

\title{\fontsize{21.5}{28}\selectfont
The Limits of Ohmic Electromagnetism:\\
Neutrality, Locality and Microcausality
}

\author[a,b]{Thomas Colas,}
\author[a]{Lennard Dufner,}
\author[a]{Eren Firat,}
\author[a]{and Enrico Pajer}

\affiliation[a]{Department of Applied Mathematics and Theoretical Physics, University of Cambridge, Wilberforce Road, Cambridge, CB3 0WA, UK}
\affiliation[b]{AstroParticule et Cosmologie, Université Paris Diderot, 10 rue Alice Domon et Léonie Duquet, 75205 Paris Cedex 13, France}
\emailAdd{tcolas@apc.in2p3.fr}
\emailAdd{ld689@cam.ac.uk}
\emailAdd{ecf40@cam.ac.uk}
\emailAdd{enrico.pajer@gmail.com}

\begin{document}

\sloppy

\abstract{
Two familiar descriptions of electromagnetism in an Ohmic conductor are the first-order theory of magnetic diffusion and Maxwell's theory coupled to charge density. Here we investigate an intermediate description retaining only the two second-order photon polarizations, within the recently proposed framework of open electromagnetism. While the resulting ``Ohmic electromagnetism'' obeys standard gauge invariance, it is only manifestly local in terms of new advanced variables that transform according to a deformed advanced gauge symmetry. We show that Ohmic electromagnetism violates a microcausality constraint on the electric response unless one excludes certain longitudinal electric sources.
Next we consider the Crossley-Glorioso-Liu theory and show that there is no kinematic regime where charge relaxation can be gapped while both photon modes are retained. However, whenever the theory is tuned to allow for a consistent truncation to the neutral sector, that truncation matches Ohmic electromagnetism. We conclude that Ohmic electromagnetism is not a microcausal EFT but may be useful as a consistent neutral truncation. Non-Ohmic open electromagnetism remains a viable class of low-energy EFTs. 
} 

\maketitle
\section{Introduction}

A microscopic description of everything that couples to the degrees of freedom we observe is often unavailable or impractical. We can nevertheless treat the observed degrees of freedom as an \textit{open system} and account systematically for the effects of the environment, including dissipation, noise and entropy production~\cite{FEYNMAN1963118,Liu:2018kfw, Hongo:2018ant, Colas:2023wxa, Colas:2024lse}. Here, we focus on the construction of open gauge theories as effective field theories (EFTs) at low energies and study a simple case: electromagnetism in an Ohmic conductor. 
Two effective descriptions are well known. The first is \textit{magnetic diffusion} in the deep infrared. The displacement current is subleading, so Amp\`ere's law together with Ohm's law fixes the electric field in terms of the curl of the magnetic field. Faraday's law then gives a diffusion equation for the magnetic field, which is first order in time~\cite{Landry:2022nog}. The second is \textit{charge diffusion}. At frequencies where charge relaxation can be resolved, one retains both the electromagnetic field \textit{and} fluctuations of the charge density. 
This description corresponds to the theory of charge diffusion developed by Crossley, Glorioso and Liu~\cite{Crossley:2015evo, Liu:2018kfw} (hereafter CGL theory) with a dynamical electromagnetic field. It contains three degrees of freedom: two transverse photon polarisations and one longitudinal mode associated with charge relaxation.
Is there an intermediate regime in which charge fluctuations can be integrated out and the two transverse photon polarizations obey a local damped wave equation that is second order in time?

In earlier work, some of us proposed \textit{open E\&M} as a theory retaining only the dissipative dynamics of the electromagnetic field in a medium~\cite{Salcedo:2024nex}. When the leading dissipative dynamics of the transverse photons is the one occurring in an Ohmic conductor with a non-vanishing conductivity, we refer to this theory as \textit{Ohmic E\&M}. Hence, Ohmic E\&M is a subclass of open E\&M whose leading terms are as in \Eq{eq:action_projected_intro}.
An unusual feature of this proposal was its treatment of gauge invariance. Doubling the gauge field on the Schwinger--Keldysh contour gives two gauge transformations. The retarded transformation acts identically on the two branches, while the advanced transformation acts oppositely. The construction in~\cite{Salcedo:2024nex} and therefore the subclass of Ohmic E\&M imposed only retarded gauge invariance and found that, in the linear deterministic theory, an advanced gauge symmetry emerged automatically, with a transformation law \textit{deformed} by dissipation \cite{Christodoulidis:2025ymc}.

A few aspects of this result remained puzzling and attracted additional scrutiny. First, in explicit microscopic models, integrating out charged matter preserves the ordinary advanced gauge symmetry of the influence functional~\cite{Kaplanek:2025moq,Kaplanek:2026kpp}. Second, the Schwinger--Keldysh theory of charge diffusion developed by Crossley, Glorioso and Liu~\cite{Crossley:2015evo} retains an independent charge-density mode when the electromagnetic field is made dynamical. To recover the Ohmic E\&M proposal from such a theory, we must explain both what becomes of this mode and how the deformed advanced symmetry arises. A further question, already apparent from the bottom up, is whether the construction survives nonlinear interactions. An additional difficulty arises when one tries to adapt this minimal construction to describe the dissipative regime of gravity~\cite{Salcedo:2025ezu, Salcedo:2026cqb}, instead of modelling the environment as an hydrodynamic sector as advocated in \cite{Lau:2024mqm, Nishii:2026mlo}. As discussed in \cite{Christodoulidis:2025ymc}, dissipative terms that break advanced symmetries must lead to deformed identities among the equations of motion. Indeed, it was shown in~\cite{Christodoulidis:2025vxz} that generic open operators can overconstrain the linearized scalar equations, eliminating the propagating scalar. If the scalar reappears nonlinearly, it has no free propagator about that background and the theory is strongly coupled. Christodoulidis and Gong also showed that a particular choice of dissipation removes this particular obstruction, which can also be understood in terms of the general counting of degrees of freedom for open theories with constraints and gauge symmetries developed in \cite{Lausdei:2026iwe}.
It remained unclear whether this issue also affects Ohmic E\&M and, if yes, how it is resolved. In this work, we clarify all of the above points and highlight the role of microcausality in constraining the dissipative dynamics of gauge fields (see \cite{Kovtun:2005ev,Herzog:2007ij,Creminelli:2024lhd,Hui:2025aja,Cheung:2026wrz} for related discussions). 


\paragraph{Summary.} For the convenience of the busy modern reader, we summarize here our main findings. 
\begin{itemize}
    \item We assume to be in the presence of an Ohmic conductor with non-vanishing conductivity $\sigma>0$. This in turn requires that the leading free theory at lowest derivative level contains the terms
    \begin{align}\label{eq:action_projected_intro}
    S = -\int \dd^4 x \, \left[  \mathbf{a}_T \left( \partial_t^2 + \gamma \partial_t - \cts \partial_i^2 \right) \bfAT + a_0 \nabla \cdot \mathbf E +\dots \right].
    \end{align}
    with non-vanishing $\gamma$. Stability imposes $\gamma>0$. This is the main theory we study here and we will refer to it as Ohmic E\&M.
    \item We begin from the bottom-up construction in \Sec{sec:bottom_up}. The deformed advanced gauge symmetry implies an identity among the equations of motion that ensures the time evolution preserves Gauss's law. A generic interaction spoils this identity and hence perturbativity of theory. This is the Ohmic E\&M analog of the obstruction found in \cite{Christodoulidis:2025ymc, Christodoulidis:2025vxz}. Requiring the interactions to respect the same deformed advanced symmetry preserves the identity and allows us to construct the non-linear action to arbitrary order in the advanced field. The low-energy limit recovers magnetic diffusion~\cite{Landry:2022nog}.
    \item The deformed advanced symmetry is related to the standard advanced symmetry by the advanced field redefinition
    \begin{align}
          a_0 \to a_0 - \gamma \frac{\partial_j a_j}{\nabla^2} , \qquad a_i \to a_i ,
    \end{align}
    which is distinct from the one advocated in \cite{Kaplanek:2025moq}. When this invertible, local in time redefinition is performed consistently in the full generating functional, including sources, it does not change the theory. 
    The main advantage of the new variables is to make locality of the \textit{unsourced} Schwinger-Keldysh functional manifest. 
    \item An important limitation of Ohmic E\&M becomes apparent when we ask how the electric field responds to a localized source. For a generic source, the retarded electric response extends to arbitrarily large distances at any positive time, in violation of microcausality. However, if one restricts to divergence-free electric sources, this tail drops out of the response (magnetic sources are unconstrained) and the response is local and causal. We stress that the theory still predict the longitudinal electric response to transverse sources. Nonlinearly, Gauss's law in the neutral sector requires the electric displacement $\bf{D}$ to have vanishing divergence, while the electric field $\bf{E} $ can develop a longitudinal component fixed by the dynamical fields.
    \item We next ask whether this Ohmic E\&M can emerge from integrating out charge fluctuations. In \Sec{sec:top-down} we start from CGL theory \cite{Crossley:2015evo}. In the deep infrared, the only surviving branch describes magnetic diffusion. At higher frequencies we recover the second transverse branch of the two-polarization theory. The obstruction is that, at zero wavenumber, this branch and the longitudinal charge mode relax at precisely the same rate. There is therefore no frequency window valid for unrestricted wavenumbers\footnote{A separation of scale does exist if we restrict to a window of wavenumbers. However, this leads to a theory that is non-local in space.} in which we can integrate out charge fluctuations and retain both branches of each photon polarization in a local effective action (see Fig.~\ref{fig:cgl-pole-trajectories}). Ohmic E\&M therefore, cannot be derived as an unrestricted local low-energy EFT, in agreement with the microcausality violation encountered above. 
    \item We show that Ohmic E\&M is obtained as a \textit{consistent truncation} to the charge-neutral sector of a parent\footnote{We avoid using the term ``UV theories'', as consistent truncations do not exhibit a separation in energy scales.} CGL theory, whenever the latter admits one. We exhibit infinite-dimensional families of parent CGL theories whose couplings are tuned so that configurations with vanishing local charge density remain neutral under deterministic evolution. Restricting to these configurations defines a consistent truncation, since every solution of the reduced equations also solves the parent equations. A change of variables in the advanced sector then brings the reduced deterministic action to the local form of Ohmic E\&M with deformed advanced gauge symmetry. 
    \item The distinction between a consistent truncation and a low-energy EFT matters. In thermal equilibrium, the fluctuation--dissipation relation ties Ohmic damping to current noise whose divergence generates local charge fluctuations even from neutral initial data. Independently, radiative corrections in the parent theory generically spoil the tuning that keeps the neutral sector closed. Ohmic E\&M thus is not a generic low-energy EFT for dissipative electromagnetic dynamics but is useful as a consistent truncation when initial conditions and the chosen sources keep the system within this sector.
\end{itemize}


\paragraph{Notation and conventions.} We denote antisymmetrization by $T_{[ij]}=\frac12(T_{ij}-T_{ji})$.
Our convention for the electric field is $E_i=F_{i0}=F^{0i}$. In the Schwinger-Keldysh path integral, the advanced and retarded electric and magnetic fields are respectively
\begin{align}\label{eq:pmdef}
     E_{ai}&=E_{+i}-E_{-i}
=\partial_i a_0-\partial_t a_i\,,&
\qquad
\mathbf B_a&=\mathbf B_+-\mathbf B_-
=\nabla\times\mathbf a\,.\\
    E_{i}&=\frac12 (E_{+i}+E_{-i})=\partial_iA_0-\partial_t A_i,
    &
    \mathbf B &=\frac12 (\mathbf B_++\mathbf B_- )=\nabla\times \mathbf A\,.
\end{align}
We find it convenient to perform field redefinitions of the advanced variables according to
\begin{align}
    \tilde{a}_0 = a_0 - \gamma a_L , \qquad  \tilde{a}_i = a_i\, ,
\end{align}
Then we use both a standard and a deformed advanced field strength
\begin{align}
 f_{\mu\nu}&\equiv\partial_\mu a_\nu-\partial_\nu a_\mu\,, \\
      \tilde f_{ij} &= \partial_i \tilde{a}_j - \partial_j \tilde{a}_i, &
    \tilde f_{0i} &= \partial_t \tilde{a}_i - \partial_i \tilde{a}_0 - \gamma \tilde{a}_i .
\end{align}
For the Fourier transform, we use
\begin{align}
    f(t)&=\int\frac{d\omega}{2\pi}e^{-i\omega t}f(\omega)\,, &f(\bfx)=\int\frac{d^3k}{(2\pi)^3}e^{i\bfk \bfx}f(\bfk)\,, 
\end{align}
so that $\partial_t \to -i\omega$ and $\partial_i\to i k_i$. Causality and stability require $\gamma\geq 0$. We work in units such that the speed of light in vacuum is $c=1$ and we keep the transverse speed of light in the medium $c_T$ explicit throughout. 


\section{Bottom-up: transverse electromagnetism in a medium}\label{sec:bottom_up}

In this section, we construct a dissipative theory describing the two transverse polarizations of a photon in an unknown environment. We adopt a bottom-up perspective, assuming locality of the theory while remaining agnostic about the properties of the environment.
In \Sec{sec:lin_dyn}, we review the linear theory and the emergence of a deformed advanced gauge symmetry.
In \Sec{sec:int_thy}, we illustrate how a naive nonlinear extension can spoil the preservation of Gauss's constraint.
In \Sec{sec:nonlin_thy}, we show how imposing the deformed advanced gauge symmetry circumvents this obstruction and allows us to construct a consistent theory to all orders in the fields.
\Sec{subsec:MD} shows how this theory reduces to the known theory of magnetic diffusion in the limit of large dissipation.
Finally, in \Sec{sec:sources}, we show that the electric response to longitudinal sources is nonlocal and violates microcausality, restricting the applicability of the theory to the charge-neutral sector of electromagnetism.

\paragraph{The Schwinger-Keldysh formalism.} 
We use the Schwinger–Keldysh formalism \cite{Schwinger:1960qe, Keldysh:1964ud} to describe dissipative and stochastic effects. 
We provide a brief review of this formalism below -- for more detailed reviews see e.g. \cite{kamenev_2011, 2016RPPh...79i6001S, Liu:2018kfw, Colas:2025app, Pajer:2026fuo, Fumagalli:2026ebh}.

In a closed theory with a pure initial state, we compute transition amplitudes from an initial state to a final state via a single path integral over all fields $\phi$ of the theory:
\begin{align}
    \langle \varphi_f | U(t_f, t_i) |\varphi_i \rangle = \int_{\varphi_i}^{\varphi_f} \mathcal{D}\phi \, e^{i S[\phi]} .
\end{align}
Conversely, the evolution of a density matrix element is governed by two time evolution operators, and hence computed by a doubled path integral:
\begin{align}\label{eq:dens_evo}
    \langle \varphi_f | \hat{\rho}(t) |\varphi_i \rangle = \langle \varphi_f | \hat{U} \hat{\rho}_0 \hat{U}^\dagger |\varphi_i \rangle = \sum_{\varphi_3, \varphi_4} \int_{\varphi_4}^{\varphi_f} \mathcal{D}\phi_+ \int_{\varphi_3}^{\varphi_i} \mathcal{D}\phi_- \, e^{i S[\phi_+] - iS[\phi_-] } \langle \varphi_4 | \hat{\rho}_0 |\varphi_3 \rangle .
\end{align}
Here, $\phi_+$ denotes fields describing the $U$-evolution, whereas $\phi_-$ fields come from $U^\dagger$. 
Expectation values of operators at fixed time $t_f$ are computed via $\Tr\left[\rho(t_f) \mathcal{O}\right]$, which leads to the final-time boundary conditions
\begin{align}
    \phi_+(t_f) = \phi_-(t_f) .
\end{align}
An open theory is described by a \textit{reduced} density matrix $\rho_{\mathrm{red}}$, which is obtained after tracing out additional environmental degrees of freedom that are not captured by $\phi_\pm$~\cite{Colas:2021llj,Colas:2022hlq,Colas:2022kfu,
Colas:2024xjy,Burgess:2024eng,Colas:2024ysu}. 
This process may in general induce interactions between $\phi_+$ and $\phi_-$, such that we have to add the Feynman-Vernon influence functional \cite{FEYNMAN1963118, Colas:2025ind} $S_{\rm FV}$ to $S[\phi_+] - S[\phi_-]$ in \Eq{eq:dens_evo}, leaving:
\begin{align}
    S_{\rm eff}[\phi_+, \phi_-] = S[\phi_+] - S[\phi_-] + S_{\rm FV}[\phi_+, \phi_-] .
\end{align}
A convenient basis to work in is the so-called \textit{Keldysh-basis}, defined via 
\begin{align}
    \phi_r \equiv \frac12 \left(\phi_+ + \phi_- \right) , \qquad \phi_a \equiv \phi_+ - \phi_- .
\end{align}
$\phi_r$ is dubbed ``retarded'' field, whereas $\phi_a$ is referred to as ``advanced''.
The causality structure is more manifest in this basis, since advanced fields do not propagate.
Requiring $\Tr(\rho_{\rm red})=1$, $\rho_{\rm red}^\dagger = \rho_{\rm red}$ and $\rho_{\rm red} \geq 0$ results in the \textit{non-equilibrium constraints} on $S_{\rm eff}$ \cite{Calzetta:2008iqa, Crossley:2015evo, Glorioso:2016gsa, Liu:2018kfw}:
\begin{align}
    S_{\rm eff}[\phi_r, \phi_a=0] &= 0 , \label{eq:neq_1}\\
    S_{\rm eff}[\phi_r, \phi_a]^* &= -S_{\rm eff}[\phi_r, -\phi_a] , \label{eq:neq_2}\\
    \Im \mathrm{m} \, S_{\rm eff}[\phi_r, \phi_a] &\geq 0 . \label{eq:neq_3}
\end{align}
The first constraint \eqref{eq:neq_1} tells us that the effective action has to start at least linear in advanced fields.  
\Eq{eq:neq_2} constraints terms with an odd number of advanced fields to be purely real, whereas terms with even numbers of advanced fields must be purely imaginary. 
Finally, \Eq{eq:neq_3} requires the coefficients of imaginary terms to be non-negative.


\subsection{Linear dynamics}\label{sec:lin_dyn}

Our goal is to construct a bottom-up EFT, which describes the propagation of dissipative, transverse electromagnetic waves. Introducing dissipative effect is simplest at the level of equations of motion, when working in the Coulomb gauge, where ${\mathbf{A}} ={\mathbf{A}}_T $ and $\partial_i A_{Ti} = 0$. The free equation of motion up to two derivatives should then be given by
\begin{align}\label{eq:AT_eom}
    \Ddot{\mathbf{A}}_T + \gamma \dot{\mathbf{A}}_T - \cts \partial_i^2 \bfAT = 0, 
\end{align}
which indeed results in two damped modes:
\begin{equation}\label{eq:dispersion}
    \omega_\pm = -\frac{i\gamma}{2}
    \pm \sqrt{ \cts k^2-\frac{\gamma^2}{4}}.
\end{equation}
 Here $\ct$ describes the speed of propagation of the transverse modes in the medium. We imposed invariance under parity, which kills a potential term that describes birefringence. 
As $\gamma$ describes dissipation into the unspecified medium, one can not obtain \Eq{eq:AT_eom} from a standard (in-out) Lagrangian \cite{kamenev_2011, 2016RPPh...79i6001S, Liu:2018kfw, Colas:2025app, Pajer:2026fuo, Fumagalli:2026ebh}.

Instead, we will use the Schwinger-Keldysh formalism \cite{Schwinger:1960qe, Keldysh:1964ud}, which can further capture dissipative and stochastic phenomena~\cite{Salcedo:2024smn,
Cespedes:2026fdp}. 
Identifying $\bfAT$ as the (physical) retarded field, and introducing its advanced counterpart $\mathbf{a}_T$, allows us to write a Schwinger-Keldysh action which produces \Eq{eq:AT_eom}:
\begin{align}\label{eq:action_projected}
    S = -\int \dd^4 x \, \left[  \mathbf{a}_T \left( \partial_t^2 + \gamma \partial_t - \cts \partial_i^2 \right) \bfAT + a_0 \nabla \cdot \mathbf E \right].
\end{align}
where we have reintroduced the temporal components of the gauge fields $A_0$ and $a_0$, and imposed Gauss law
\begin{align}
    \nabla \cdot \mathbf E = \partial_i \left( \partial_i A_0 - \partial_t A_i \right) = 0 .
\end{align}
Note that Gauss's law is the only gauge-invariant scalar equation we can write down in the free theory at this order in derivatives.
As we would like to restrict our theory to transverse modes, we demand the source term on the right hand side to vanish: $\rho = 0$. This has no consequence on the equation of motion \eqref{eq:AT_eom}, which is obtained immediatly by varying the action with respect to $\mathbf{a}_T$.

One can straightforwardly restore full gauge invariance by making the replacements $A_{T,i} \to P^T_{ij} A_j$ and  $a_0 \to a_0 - \partial_t a_L $, where 
\begin{align}\label{eq:T_projector}
    a_L \equiv \frac{\partial_j a_j}{\nabla^2}\, \quad \textnormal{and}\quad P^T_{ij} \equiv \delta_{ij} - \frac{\partial_i \partial_j}{\nabla^2} .
\end{align}
This leaves us with
\begin{align}\label{eq:S2_pre_redef}
    S = -\int \dd^4 x \, \left[  P^T \mathbf{a} \left( \partial_t^2 + \gamma \partial_t - \cts \partial_i^2 \right) P^T \mathbf{A} + \left( a_0 - \partial_t a_L \right)\partial_i \left( \partial_i A_0 - \partial_t A_i  \right) \right] .
\end{align}
Since both fields are transversally projected via $P^T_{ij}$ in \Eq{eq:T_projector}, the action is trivially invariant under two copies of the U(1)-gauge symmetry: 
\begin{align}
    &\text{U(1)}_r: \quad A_\mu \to A_\mu + \partial_\mu \alpha_r,
    &&a_\mu \to a_\mu, \Big. \label{eq:ret_gauge} \\
    &\text{U(1)}_a: \quad A_\mu \to A_\mu,
    &&a_\mu \to a_\mu + \partial_\mu \alpha_a \label{eq:standard_adv_gauge}.
\end{align}

Using $\left(P^T\right)^2=P^T$ and integrating by parts, we can rewrite equation \eqref{eq:S2_pre_redef} as
\begin{align}
    S=\int d^4x\left[
    (\partial_t-\gamma) P^T_{ij} a_{j}\,F_{0i}
    -\partial_i(a_0-\partial_t a_L)\,F_{0i}
    - \cts \partial_{[i} a_{j]}  F_{ij}\right],
\end{align}
where $F_{\mu\nu} = \partial_\mu A_\nu - \partial_\nu A_\mu$ denotes the retarded field strength tensor. 
Next, we can combine the advanced terms multiplying $F_{0i}$:
\begin{align}
    S=\int d^4x\left[
    \left(\partial_t-\gamma\right)a_{i}\,F_{0i}
    -\partial_i\left(a_0-\gamma \frac{\partial_j a_j}{\nabla^2}\right)\,F_{0i}
    - \cts \partial_{[i} a_{j]}  F_{ij}\right],
\end{align}
This action is manifestly gauge invariant. However, despite starting from a local equation of motion for $\mathbf{A}_T$ in \Eq{eq:AT_eom}, this action now appears to be non-local.
The emergence of non-local terms can be traced back to the non-locality of the projector in \Eq{eq:T_projector}. Notice that this doesn't happen in the non-dissipative case: when $\gamma$ vanishes, the projector drops out from the action and we recover the standard Maxwell action. This simply highlights the fact that when including the dissipative term in \Eq{eq:AT_eom}, we cannot maintain both manifest gauge invariance and manifest locality. One can work around this obstruction by performing a field redefinition of the form
\begin{align}\label{eq:adv_redef}
    a_0 \to \tilde{a}_0 = a_0 - \gamma a_L , \qquad a_i \to \tilde{a}_i = a_i\, ,
\end{align}
This absorbs all appearances of $a_L$ and consequently all apparent non-localities. 
This shift is a linear, local in time, invertible field redefinition. It can therefore not change the physics, and leaves all gauge-invariant observables unchanged provided one modifies the coupling to external sources accordingly, as will be addressed in \Sec{sec:sources}.

After applying \Eq{eq:adv_redef}, the resulting theory is given by
\begin{equation}\label{eq:EM_action_a}
    S_{\mathrm{EM}}^{(1)}
    = \int d^4x \left[-\tilde a_0\partial_iF^{0i}-\tilde a_i\big(\partial_0F^{i0}+\cts\partial_jF^{ij}\big)+\gamma\tilde a_iF^{0i}\right] .
\end{equation}
The cost of this is that, due to the redefinition in \Eq{eq:adv_redef}, the resulting action is no longer invariant under ordinary advanced gauge transformation, but rather under a \textit{deformed} version: 
\begin{align}
    &{\text{U(1)}}_{a, \, \text{def}}: \quad A_\mu \to A_\mu,
    &&\tilde{a}_\mu \to \tilde{a}_\mu + \partial_\mu \alpha_a - \gamma \delta^0_\mu \alpha_a \label{eq:sdef_adv_gauge}.
\end{align}
To make this invariance manifest, we can introduce the \textit{deformed} advanced field strength tensor:
\begin{equation}
\begin{aligned}
    \tilde f_{ij} &= \partial_i \tilde{a}_j - \partial_j \tilde{a}_i,\\
    \tilde f_{0i} &= \partial_t \tilde{a}_i - \partial_i \tilde{a}_0 - \gamma \tilde{a}_i,
\end{aligned}\label{eq:deformedsym}
\end{equation}
and rewrite the action in \Eq{eq:EM_action_a} as
\begin{equation}\label{eq:action_EM}
    S_{\mathrm{EM}}^{(1)}
    = -\int d^4x\, \big[\tilde f_{0i}F^{0i}+\frac{\cts}{2}\tilde f_{ij}F^{ij}\big].
\end{equation}
The most general free action invariant under the retarded gauge transformation of \Eq{eq:ret_gauge} has been constructed to all orders in derivatives in \cite{Salcedo:2024nex}. 
 Our free action in \Eq{eq:action_EM} is the parity-invariant truncation of that action at second order in derivatives \\

The equations of motion are obtained from \Eq{eq:action_EM} by varying with respect to the advanced field $\tilde{a}_\mu$:
\begin{align}\label{eq:eom_free}
    \mathcal{E}^0
    &\equiv \frac{\delta S_{\mathrm{EM}}^{(1)}}{\delta \tilde{a}_0} \Big{|}_{\tilde{a}_\mu=0}
    = -\partial_i F^{0 i} , \\  
    \mathcal{E}^i
    &\equiv \frac{\delta S_{\mathrm{EM}}^{(1)}}{\delta \tilde{a}_i} \Big{|}_{\tilde{a}_\mu=0}
    = -\partial_0 F^{i0}-\cts \partial_jF^{ij}+\gamma F^{0i}.
\end{align}
Their transverse spatial part gives precisely \Eq{eq:AT_eom}.
Meanwhile, their temporal and longitudinal components are given by
\begin{equation}
    \mathcal{E}^0 = -ikE_L = 0,
    \qquad
    \mathcal{E}_L =(\partial_t+\gamma)E_L = 0,
\end{equation}
which demand $E_L = 0$ and consequently ensure the absence of longitudinal modes. 
Invariance under deformed advanced gauge transformations \eqref{eq:sdef_adv_gauge} imply the Noether identity:
\begin{align}\label{eq:Noether_id}
    \partial_\mu \mathcal{E}^\mu + \gamma \mathcal{E}^0 = 0 , 
\end{align}
which holds off-shell.
The dynamical significance of this identity can be seen as follows: 
once the spatial equations $\mathcal{E}^i=0$ hold, the Noether identity reduces to $(\partial_t + \gamma) \mathcal{E}^0=0$. 
Thus initial data satisfying $\mathcal E^0=0$ continue to do so.
The temporal equation is Gauss's constraint, and the deformed
advanced symmetry ensures that the spatial evolution preserves
it. The four equations are therefore not independent. 
This will play an important role when going past the linear theory.\\ 

In summary, the theory described by \Eq{eq:action_EM} has two physical electromagnetic degrees
of freedom and no physical longitudinal mode. Retarded gauge
invariance removes one off-shell component of $A_\mu$, while
Gauss's constraint removes the remaining longitudinal dynamics.
The deformed advanced gauge symmetry supplies the differential
identity that makes this constraint compatible with the spatial
evolution. It thus permits a consistent dissipative theory of
the electromagnetic field without an explicit matter current.
In the next two subsections, we show how preserving invariance under deformed advanced gauge transformations becomes crucial when extending the theory to include interactions.

\subsection{A naive non-linear extension and its obstruction}\label{sec:int_thy} 

The consistency of the free theory relies on the differential identity associated with its deformed advanced gauge symmetry \eqref{eq:Noether_id}. 
In fact, as shown in \cite{Salcedo:2024nex}, at the level of the free theory, such gauge symmetry arises automatically, if we imposes the gauge symmetry of the retarded field $A^\mu$. A generic nonlinear interaction need not preserve this identity. In this subsection, we show that one has to preserve the deformed gauge symmetry at all order for the equations of motion of the theory to propagate the required two transverse degrees of freedom. 

To illustrate the obstruction arising in the presence of generic nonlinear interactions, consider
\begin{equation}\label{eq:action_obstr}
    S_{\rm obstr} = \int d^4x \left[
    -(1+\beta F^2) \left( 2\partial_{[0} \tilde{a}_{i]}\, F^{0i}
    + \cts \, \partial_{[i} \tilde{a}_{j]}\, F^{ij} \right)
    +( \gamma + \alpha F^2 )\tilde{a}_i F^{0i}
    \right],
    \qquad
    F^2 \equiv F_{\rho\sigma}F^{\rho\sigma}.
\end{equation}
The interaction is linear in the advanced field and cubic in the retarded field. It preserves ordinary retarded gauge invariance, homogeneity, isotropy, and parity. Nevertheless, these properties alone do not ensure that it provides a consistent perturbative extension of the free theory.

Varying the action with respect to the advanced fields gives the equations of motion
\begin{align}
    \nabla \cdot \left[ (1+\beta F^2)\mathbf{E} \right] &= 0, \label{eq:eom_t_obstr} \\
    -\partial_t \left[ (1+\beta F^2)\mathbf{E} \right]
    + \cts \nabla \times \left[ (1+\beta F^2)\mathbf{B} \right] 
    - \left(\gamma + \alpha F^2 \right)\mathbf{E}
    &= 0. \label{eq:eom_i_obstr}
\end{align}
Taking the divergence of the spatial equation gives
\begin{align}
    (\partial_t+\gamma)\nabla\cdot\left[(1+\beta F^2)\mathbf E\right]
    =-(\alpha- \gamma\beta)\nabla\cdot(F^2\mathbf E).
 \label{eq:div_obstr}
\end{align}
Consequently, for generic $\alpha$ and $\beta$, imposing Gauss’s law \eqref{eq:eom_t_obstr} requires the additional nonlinear condition
\begin{equation} 
    \nabla\cdot(F^2\mathbf E) = 0.
\end{equation}
This condition is not implied Gauss's law \eqref{eq:eom_t_obstr} itself and therefore constitutes a new constraint on the initial condition of the theory.

Equivalently, in spatial Fourier space, Gauss’s law gives 
\begin{align}\label{eq:Gauss_FS}
    E_L(k) + \beta \left[F^2\mathbf{E} \right]_L (\mathbf{k}) = 0 ,
\end{align}
for $k \neq 0$. 
Preserving this constraint under the spatial equations of motion further requires
\begin{align}\label{eq:2nd_constr_FS}
    \left[F^2\mathbf{E}\right]_L (\mathbf{k}) = 0 ,
\end{align}
where we have assumed $\alpha \neq \gamma \beta$. 
The two constraints in \Eqs{eq:Gauss_FS} and \eqref{eq:2nd_constr_FS} can be rewritten as 
\begin{align}
    E_L(k) = 0 , \qquad  \left[F^2\mathbf{E}_T\right]_L (\mathbf{k}) = 0 .
\end{align}
The Fourier transform of the product is a convolution, and a product of a scalar with a transverse vector need not be transverse. Thus the longitudinal spatial equation imposes an additional constraint on the transverse configurations. Nontrivial solutions can still exist when this condition is satisfied, but generic initial data allowed by the free theory are no longer admissible.

This change of the number of constraints obstructs a regular perturbative expansion around generic free solutions. Suppose that
\begin{equation}
    F_{\mu\nu}
    = F_{\mu\nu}^{(0)}
    + \epsilon F_{\mu\nu}^{(1)}
    + O(\epsilon^2),
\end{equation}
with $\epsilon \sim \alpha, \beta$ small.
At zeroth order, $F^{(0)}_{\mu\nu}$ obeys the free equations. At first order, however, \Eq{eq:div_obstr} requires
\begin{equation}
E_i^{(0)}\partial_i
\left(F_{\rho\sigma}^{(0)}F^{(0)\rho\sigma}\right)
= 0.
\end{equation}
This is a new restriction on the zeroth-order solution itself,
rather than an equation determining its first-order correction.
A generic free solution fails to satisfy it, and no choice
of $F_{\mu\nu}^{(1)}$ can repair that failure.

Note that introducing an advanced Stückelberg field does not help. 
With such a field at hand, we would now have an advanced symmetry, and consequently a gauge identity among the equations, however, we also have one more equation of motion because of the new advanced Stückelberg field.
Therefore, the mismatch remains: we now have five equations of motion related by one gauge identity, leaving four independent equations for still three variables after we gauge-fix in the retarded sector.

\paragraph{How to cure the obstruction.}

Tuning $\alpha = \gamma \beta$ removes the term on the right hand side in \Eq{eq:div_obstr} for all field configurations and consequently cures the above obstruction. 
Of course, this tuning is nothing but the limit in which an advanced gauge symmetry emerges. 
This tuning lets us rewrite the total action as
\begin{equation}\label{eq:obstr_fixed}
    \left.S_{\rm obstr}\right|_{\alpha=\gamma\beta} = -\int d^4x\,  (1+\beta F^2)\left(\tilde f_{0i}F^{0i}+\frac{\cts}{2}\tilde f_{ij}F^{ij}\right).
\end{equation}
The resulting action is manifestly invariant under deformed advanced gauge transformations. 
Just as in the free theory, this invariance implies the Noether identity in \Eq{eq:Noether_id} among the equations of motion of \Eq{eq:obstr_fixed}, which now holds non-linearly. 
This ensures the preservation of Gauss's law and hence cures the obstruction.

\subsection{All order non-linear theory with deformed advanced gauge symmetry}\label{sec:nonlin_thy}

We are now in a position to construct the most general non-linear action which describes the two damped transverse degrees of freedom of the electromagnetic field.
The previous example illustrated the difficulty with adding generic nonlinear interactions: the gauge identity relating the free equations is lost, and an equation that was previously redundant can become an additional constraint. 
Such a constraint may restrict the zeroth-order solutions rather than determine their perturbative corrections.
A natural way to avoid this mismatch between independent equations and variables is to preserve a gauge symmetry that enforces their dependence. 

In our case, we want to preserve the deformed advanced gauge symmetry \eqref{eq:sdef_adv_gauge} and hence are only allowed to construct the theory out of objects invariant under this symmetry. 
Consequently, the most general non-linear action is given by:
\begin{equation}\label{eq:full_action}
    S = \int \dd^4 x \, \mathcal{L}\left(\tilde{f}_{\mu\nu}, F_{\mu\nu}, n_\mu, \partial_\mu\right) \,.
\end{equation}
where $n_\mu = (1, \mathbf{0})$ is the four-vector of the rest-frame of the medium, which we assume to be aligned with our coordinate system for simplicity. 
We can expand $\mathcal{L}$ following two schemes: a low-energy expansion in number of derivatives and a semi-classical expansion in number of advanced fields \cite{2016RPPh...79i6001S, Liu:2018kfw, Colas:2025app, Pajer:2026fuo, Fumagalli:2026ebh}. 
Due to the latter, one usually expands the effective action $S$ in powers of advanced fields as
\begin{equation}
    S = S^{(1)} + S^{(2)} + \dots ,
\end{equation}
where $S^{(0)} = 0$ due to the non-equilibrium constraint in \Eq{eq:neq_1}.

\paragraph{General deterministic action.}

\noindent The most general deterministic part of the action, $S^{(1)}$, is given by
\begin{equation}\label{eq:S_det}
    S^{(1)} = -\frac{1}{2}\int d^4x\, \tilde f_{\mu\nu}H^{\mu\nu}[F,\partial F,\ldots],
    \qquad
    H^{\mu\nu} = -H^{\nu\mu}.
\end{equation}
The real tensor $H^{\mu\nu}$ is a local functional of the retarded field. Its indices are contracted using the rotationally invariant spatial tensors and the preferred time direction. 
The deterministic equations of motion, following from \Eq{eq:S_det}, are given by
\begin{equation}
    \mathcal{E}^\mu
    = -\partial_\nu H^{\mu\nu} + \gamma\delta_i^\mu H^{0i}
    = 0.
\end{equation}
Due to the antisymmetry of $H^{\mu\nu}$, they obey the same off-shell gauge identity as in \Eq{eq:Noether_id}, now fully non-linear. Again, this ensures the preservation of Gauss's constraint.

At zeroth order in derivatives, we can further decompose $H^{\mu\nu}$ into all available tensor structures built out of $F^{\mu\nu}$ as:
\begin{equation}
\begin{aligned}\label{eq:S_det_expanded}
    S^{(1)} = - \int d^4x\,\Bigl[
    &c_1\tilde f_{0i}F_{i0} + c_2\tilde f_{0i}F_{ij}F_{j0} + c_3\tilde f_{0i}F_{ij}F_{jk}F_{k0}\\
    &+ \frac{c_4}{2}\tilde f_{ij}F_{ij}
    + c_5\tilde f_{ij}F_{i0}F_{jk}F_{k0}
    + c_6\tilde f_{ij}F_{i0}F_{jk}F_{kl}F_{l0}
    \Bigr],
\end{aligned}
\end{equation}
Further contractions of $F_{ij}$ and $F_{0k}$ do not generate any new, independent vector, due to the Cayley-Hamilton identity. All coefficients $c_i$ in \Eq{eq:S_det_expanded} may depend arbitrarily on the scalars
\begin{equation}
    \mathbf{E}^2,
    \qquad
    \mathbf{B}^2,
    \qquad
    (\mathbf{E}\cdot\mathbf{B})^2.
\end{equation}
The square on the last term is required due to parity-invariance.
Only $c_1$ and $c_4$ are quadratic in the fields, and all other terms start at least at cubic order.
Consequently, the free theory in \Eq{eq:action_EM} is recovered for $c_1 = 1$,  $c_4 = \cts$ and all other $c_i = 0$. For later convenience, we write the equations of motion more explicitly. Decomposing the constitutive tensor as
\begin{align}\label{eq:DandH}
    D_i:=H^{0i}\,,\qquad H_i:=\frac12\epsilon_{ijk}H^{jk}\,,
\end{align}
\Eq{eq:S_det_expanded} gives
\begin{equation}
\begin{aligned}
    \mathbf D&=(c_3 B^2-c_1)\mathbf E
        -c_2\,\mathbf E\times\mathbf B
        -c_3(\mathbf E\cdot\mathbf B)\mathbf B\,,\\
    \mathbf H&=(c_5 E^2-c_4)\mathbf B
        -c_5(\mathbf E\cdot\mathbf B)\mathbf E
        -c_6(\mathbf E\cdot\mathbf B)\,\mathbf E\times\mathbf B\,.
\end{aligned}
\label{eq:sources:constitutive}
\end{equation}
The unsourced equations of motion are then
\begin{equation}
    \begin{aligned}
        \nabla\cdot \mathbf D&=0\,, &\dot{\mathbf D}+\gamma \mathbf D 
        -\nabla\times\mathbf H
        &=0\,.
    \end{aligned}
    \label{eq:nonlinear-neutral}
\end{equation}


\paragraph{Ordinary advanced gauge symmetry.} It is instructive to see how the field redefinition of advanced variables in \eqref{eq:adv_redef} has affected the construction of the fully non-linear theory. Using \Eq{eq:adv_redef}, we can write the deformed advanced field strength in terms of the original branch-difference field
$a_\mu=A_\mu^+-A_\mu^-$, with
\begin{equation}
    \tilde f_{ij}=\partial_i a_j-\partial_j a_i, \qquad \label{combo}
    \tilde f_{0i}=\partial_t a_i-\partial_i a_0-\gamma P^T_{ij}a_j .
\end{equation}
Then the full non-linear action becomes
\begin{align}
    S=S[\tilde f_{ij},\tilde f_{0i},\dots]&=S[\partial_i a_j-\partial_j a_i,\partial_t a_i-\partial_i a_0-\gamma P^T_{ij}a_j,\dots]\,.
\end{align}
This action is not manifestly local because of the inverse Laplacian in the transverse projector $P^T$. The advantage of using the advanced variables $\tilde a_\mu$, which transform according to a deformed advanced gauge symmetry, is that the source-less action in \eqref{eq:full_action} is manifestly local. One could have used the original branch-difference advanced variables $a_\mu$ throughout. In those variables however, the nonlinear theory that consistently preserves the same constraint as the free theory in  \eqref{eq:action_projected} require the non-manifestly local terms $\gamma P^T_{ij}a_j$ to appear and necessarily in the combination in \eqref{combo}. 

To make this very explicit, let's look at the deterministic action \eqref{eq:S_det}. In the original branch-difference variables, it becomes
\begin{equation}
    S^{(1)}=\int \dd^4x\,\Big[
        -(\partial_\mu a_\nu)H^{\mu\nu}
        +\gamma\,a_i P^T_{ij}H^{0j}\Big].
\end{equation}
Ordinary advanced gauge invariance is manifest in these variables. The spatial projector makes the action nonlocal, but Gauss's law
$\partial_i H^{0i}=0$ implies $P^T_{ij}H^{0j}=H^{0i}$ in the
source-free deterministic equations.

There is a price to pay for re-writing the source-free action in a manifestly local way in terms of the new advanced variables $\tilde a_\mu$: the non-manifest locality now appears in the coupling to sources. We will discuss this in detail in Sec. \ref{sec:sources}. 


\paragraph{Stochastic terms.}

The most general quadratic action in advanced fields is given by:
\begin{equation}\label{eq:S_2}
    S^{(2)}
    =\frac{i}{4}\int d^4x\,
    \tilde f_{\mu\nu}\,
    \mathcal K^{\mu\nu\rho\sigma}[F,\partial F,\ldots]\,
    \tilde f_{\rho\sigma} \, , 
\end{equation}
where $ \mathcal K^{\mu\nu\rho\sigma}$ is symmetric in $\mu \nu \leftrightarrow \rho \sigma$ and antisymmetric in $\mu \leftrightarrow \nu$ and $\rho \leftrightarrow \sigma$. 
In general, $\mathcal K^{\mu\nu\rho\sigma}$ may also contain derivatives acting on $\tilde{f}_{\rho\sigma}$.
Expanding $\mathcal K^{\mu\nu\rho\sigma}$ again in its tensorial structures gives 21 independent contributions at zeroth order in derivatives.
Integrating by parts, we can write \Eq{eq:S_2} in the advanced potentials as
\begin{align}\label{eq:S2ina}
    S^{(2)} = \frac{i}{2} \int \dd^4 x \, \tilde{a}_\mu \, \mathcal{N}^{\mu\nu}[F,\partial F,\ldots] \, \tilde{a}_\nu ,
\end{align}
Invariance of $S^{(2)}$ under deformed advanced gauge transformation ensures that this  noise kernel obeys
\begin{equation}\label{eq:noise_constraint}
    \left( \partial_\mu + \gamma \delta^0_\mu \right) \mathcal{N}^{\mu\nu} = 0 
\end{equation}
Due to self-adjointness and integration by parts, a similar equation holds when contracting the $\nu$ index.
We can use the Hubbard Stratonovich trick\footnote{Here and below, $\mathcal N^{-1}$ denotes the inverse restricted to the support of the Gaussian measure, since
\Eq{eq:noise_constraint} implies that $\mathcal N$ has a nontrivial kernel.}
\begin{align}\label{eq:HS_trick}
    e^{-\tfrac12 \tilde{a}_\mu \mathcal{N}^{\mu\nu} \tilde{a}_\nu} \sim \int \mathcal{D}\xi_\mu \exp \left[-\frac12 \xi_\mu \left(\mathcal{N}^{-1}\right)^{\mu\nu} \xi_\nu - i \tilde{a}^\mu \xi_\mu \right] ,
\end{align}
to exchange the term quadratic in $\tilde{a}^\mu$ for a linear term, upon introducing a new stochastic noise $\xi_\mu$ with zero mean and covariance kernel $\mathcal{N}^{\mu\nu}$. 
\Eq{eq:noise_constraint} ensures that this Gaussian measure is supported on stochastic forces satisfying \cite{Salcedo:2024nex}
\begin{align}\label{eq:noise_constr}
    \left( \partial_t + \gamma \right) \xi^0 + \partial_i \xi^i = 0 .
\end{align}
This constraint holds for each noise realization, in the
distributional sense, rather than only for its expectation value.
Indeed, after the Hubbard--Stratonovich transformation, the
deterministic equations \eqref{eq:nonlinear-neutral} are promoted
to the stochastic equations
\begin{equation}
    \begin{aligned}
        \nabla\cdot\mathbf D&=-\xi^0\,,
        &
        \dot{\mathbf D}+\gamma\mathbf D
        -\nabla\times\mathbf H&=\boldsymbol\xi\,.
    \end{aligned}
    \label{eq:stochastic-eom}
\end{equation}
Taking the divergence of the second equation and using
\Eq{eq:noise_constr}, we obtain
\begin{align}
    (\partial_t+\gamma)
    \left(\nabla\cdot\mathbf D+\xi^0\right)=0\,.
\end{align}
The deformed advanced gauge symmetry therefore ensures that
Gauss's constraint is preserved throughout the stochastic
evolution, for each noise realization.


\paragraph{Non-gauge invariant noise as gauge fixing.} 

A noise term that is not manifestly invariant under the deformed advanced gauge symmetry can nevertheless admit an interpretation as invariant noise together with a gauge-fixing term. This explains why \cite{Salcedo:2024nex} did not encounter any pathologies while omitting to impose deformed advanced gauge invariance of the noise terms.

To see this explicitly, suppose we take an quadratic noise term which is not invariant under deformed advanced gauge transformations, which means $\mathcal{N}^{\mu\nu}$ in \Eq{eq:S2ina} does not obey \Eq{eq:noise_constraint} anymore. 
The term $\tilde{a}^\mu \xi_\mu$ in \Eq{eq:HS_trick} may now be employed for gauge fixing. 
Write $\tilde{a}_\mu=\bar a_\mu+D_\mu\lambda$, where
$D_\mu=\partial_\mu-\gamma\delta_\mu^0$. 
The deterministic action is independent of $\lambda$ by
\Eq{eq:Noether_id}, so integrating along the advanced gauge orbit gives 
\begin{align}
    \int \mathcal{D}\lambda\,
    \exp\!\left[-i\int_x \xi^\mu D_\mu\lambda\right]
    \propto
    \delta\!\left[(\partial_t+\gamma)\xi^0+\partial_i\xi^i\right].
\end{align}
The orbit integral thus enforces \Eq{eq:noise_constr} on each noise
realization. This provides a new interpretation of the non-gauge invariant
stochastic terms introduced in~\cite{Salcedo:2024nex} as a combination
of gauge-invariant noise and a gauge-fixing prescription for the
deformed advanced gauge symmetry.

\paragraph{Higher order terms.} Nothing prevents us to continue this construction including cubic and higher terms in $\tilde{f}_{\mu\nu}$. Indeed it is straightforward to write \eqref{eq:full_action} to any desired order in the advanced fields. This then captures both non-Gaussian environmental noises and quantum non-linearities~\cite{Salcedo:2024smn,Salcedo:2026sdn}.

\subsection{Recovering magnetic diffusion}\label{subsec:MD}

A particularly relevant limit of non-linear Ohmic E\&M
is the magnetic diffusion regime. It describes the slow relaxation of magnetic fields in conducting media,
such as metals and plasmas in which bulk fluid motion can be neglected \cite{Landry:2022nog}.
Here, we expand the non-linear action around 
\begin{align}
    \ct k \ll \gamma , \qquad \omega \ll \gamma .
\end{align}
The identity
\begin{align}
    \partial_i \tilde f_{0j} - \partial_j \tilde f_{0i} = \left(\partial_t - \gamma\right) \tilde f_{ij} ,
\end{align}
allows us to expand the $\tilde{f}_{ij}$ perturbatively in terms of the $\tilde{f}_{0i}$ in this regime: 
\begin{align}\label{eq:mag_diff_elim_ij}
    \tilde f_{ij} = \frac{1}{\gamma} \left( 1 +\frac{\partial_t}{\gamma}+ \frac{\partial_t^2}{\gamma^2} + \ldots \right) \left(\partial_j \tilde f_{0i}-\partial_i \tilde f_{0j} \right) .
\end{align}
For example, the free theory in \Eq{eq:action_EM} reduces to 
\begin{align}
    S^{(1)}_{\rm EM} &= -\int \dd^4x \, \left(\tilde{f}_{0i} F^{0i} + \frac{\cts}{2} \tilde{f}_{ij} F^{ij} \right) \nonumber \\
    &= \int \dd^4 x \left[ -\mathbf{e} \cdot \mathbf{E} + \frac{\cts}{\gamma} \left(\nabla \times \mathbf{e} \right) \cdot \mathbf{B} + \frac{\cts}{\gamma^2} \left(\partial_t \nabla \times \mathbf{e} \right) \cdot \mathbf{B} + \ldots \right] ,
\end{align}
where we have introduced $e_i \equiv \tilde{f}_{0i}$. 
Dots denote higher terms in the expansion in $\partial_t \ll \gamma$. 
The leading equation of motion gives the constitutive relation:
\begin{equation}\label{eq:const_rel}
    \cts \nabla \times \mathbf{B} = \gamma \mathbf{E} .
\end{equation}
Upon taking a curl and using the Bianchi identities $\nabla \times \mathbf{E} = - \partial_t \mathbf{B}$ and $\nabla \cdot \mathbf{B} = 0$, this becomes 
\begin{align}\label{eq:magn_diff}
    \gamma \, \partial_t \mathbf{B} = \cts \nabla^2 \mathbf{B} ,
\end{align}
which describes magnetic diffusion. 
We can directly extend this free theory to include interactions.


Applying the systematic elimination of $\tilde{f}_{ij}$ via \Eq{eq:mag_diff_elim_ij} to the non-linear theory of dissipative EM in \Eq{eq:full_action} results in
\begin{align}
    S_{\rm diff} = \int \dd^4x \, \mathcal{L}_{\rm diff}\left(\mathbf{e}, \mathbf{E}, \mathbf{B}; \partial \right) .
\end{align}
Near the free diffusive regime \eqref{eq:magn_diff}, the natural power counting is \cite{Landry:2022nog}
\begin{align}
    \left[\partial_i\right]=1, \qquad \left[\partial_t\right]=2, \qquad 
    \left[\mathbf{E}\right]= \left[\mathbf{B}\right]+1 .
\end{align}
The former two follow from the free equation of motion \eqref{eq:magn_diff}, whereas the latter follows from the electric Bianchi identity (or from \Eq{eq:const_rel}). 
The entire non-linear action may again be expanded as
\begin{align}
    S_{\rm diff} = \int \dd^4x \, \left[ e_i \,\mathcal{C}_i\left(\mathbf{E}, \mathbf{B};\partial\right) + \frac{i}{2} e_i \,\mathcal{N}_{ij}\left(\mathbf{E}, \mathbf{B};\partial\right)e_j + \mathcal{O}\left(\mathbf{e}^3\right) \right] .
\end{align}
We can solve the deterministic equation $\mathcal{C}_i=0$ locally, order by order, for $\mathbf{E}$:
\begin{equation}
    \mathbf{E} = \mathbf{\mathcal{E}}_{\rm slow}\left(\mathbf{B}, \nabla \mathbf{B}, \ldots\right) .
\end{equation}
Faraday's law then yields the non-linear, diffusive evolution of $\mathbf{B}$:
\begin{align}\label{eq:magn_diff_nl_eom}
    \partial_t \mathbf{B} = - \nabla \times \mathbf{\mathcal{E}}_{\rm slow}\left(\mathbf{B}, \nabla \mathbf{B}, \ldots\right) .
\end{align}


Indeed, instead of eliminating the electric field $\mathbf{E}$ systematically from the action in \Eq{eq:full_action}, we may also construct magnetic diffusion as a bottom-up EFT, which only contains the magnetic field $\mathbf{B}$, the response field $\mathbf{e}$, and the diffusive power-counting rule $\partial_t \sim \partial_i^2$. 
Expressing the magnetic field via the retarded potential $\mathbf{B} = \nabla \times \mathbf{A}$ ensures the preservation of $\nabla \cdot \mathbf{B} = 0$ to all orders. 
It can be shown that the resulting equations of motion of this procedure will agree with \Eq{eq:magn_diff_nl_eom}.


\subsection{Sources and microcausality}
\label{sec:sources}

The deformed advanced gauge symmetry ensures that the nonlinear equations preserve their Gauss constraint. To interpret these equations as an electromagnetic theory, however, we must also specify their coupling to sources. We will show that the standard electromagnetic source prescription gives an electric response incompatible with relativistic causality. Restricting the physical electric sources to be divergence free is sufficient to remove this obstruction (and more generally see discussion around \eqref{eq:sources:admissible}). This restriction is compatible with the theory describing the neutral sector of electromagnetism in an Ohmic medium, an interpretation developed in the next section.

\paragraph{Introducing sources.} The standard Schwinger--Keldysh source coupling is
\begin{equation}
    S_{\rm src}
    =\int d^4x\,
    \left[
        \mathbf J_{E,a}\cdot\mathbf E
        +\mathbf J_{E,r}\cdot \mathbf E_a
        +\mathbf J_{B,a}\cdot\mathbf B
        +\mathbf J_{B,r}\cdot \mathbf B_a
    \right]\,,
    \label{eq:sources:physical}
\end{equation}
in terms of the retarded and advanced electric and magnetic fields, $\mathbf E, \mathbf B$ and $\mathbf E_a, \mathbf B_a$ respectively (see \eqref{eq:pmdef}).
The $r$-type sources describe physical driving, common to the two contour branches. Differentiation with respect to the $a$-type sources inserts the measured observables, after which these sources are set to zero \cite{Colas:2025app,Pajer:2026fuo}. These electric and magnetic sources are the arguments of the generating functional $Z[J_{E,a},J_{E,r},J_{B,a},J_{B,r}]$ (they should not be confused with the components of a possibly dynamical four-current) and are used to compute correlation functions. The use of these sources is most easily visible by going back to the plus and minus branches of the SK path integral (see \Eq{eq:pmdef} for our notation)
\begin{align}
    \left[ \prod_i \frac{\delta }{\delta \mathbf{J}_{E,-}(x_i)} \right] \left[\prod_j \frac{\delta }{\delta \mathbf{J}_{E,+}(x_j)} \right] Z = \langle \bar T \left( \prod_i \mathbf{\hat E}(x_i) \right) T \left( \prod_j \mathbf{\hat E}(x_j) \right) \rangle
\end{align}
and similarly for correlation functions of $\mathbf B$. Using $\tilde{f}_{0i}=(\partial_t-\gamma)\tilde{a}_i-\partial_i \tilde{a}_0$, we obtain
\begin{equation}
    E_{a i}=-\tilde{f}_{0i}-\gamma \tilde{a}_i^T,
    \qquad
    a_i^T
    =\left(\delta_{ij}-\frac{\partial_i\partial_j}{\nabla^2}\right)a_j,
    \qquad
    \mathbf B_a=\nabla\times\tilde{\mathbf a}.
\end{equation}
Consequently, the inherited source coupling in the deformed variables is
\begin{equation}
    S_{\rm src}
    =\int d^4x\,
    \left[
        \mathbf J_{E,a}\cdot\mathbf E
        -J_{E,r}^i(\tilde{f}_{0i}+\gamma \tilde{a}_i^T)
        +\mathbf J_{B,a}\cdot\mathbf B
        +\mathbf J_{B,r}\cdot(\nabla\times\tilde{\mathbf{a}})
    \right].
    \label{eq:sources:inherited}
\end{equation}
A theory is defined by both its action and its source couplings. Holding the action fixed while replacing $-\tilde{f}_{0i}-\gamma \tilde{a}_i^T$ by $-\tilde{f}_{0i}$ would instead change the theory by modifying the physical response. Moreover, \Eq{eq:sources:inherited} shows that locality of the unsourced action \eqref{eq:full_action} does not guarantee locality of its source couplings.

\paragraph{Microcausality.}
In a stationary, homogeneous state, define the retarded electric response and its Fourier transform by
\begin{equation}
\begin{aligned}
    G^R_{EE,ij}(t,\mathbf x)
    &=
    \left.
    \frac{\delta\langle E_i(t,\mathbf x)\rangle}
         {\delta J_{E,r}^j(0,\mathbf 0)}
    \right|_{J=0},
    \\
    G^R_{EE,ij}(\omega,\mathbf k)
    &=
    \int dt\,d^3x\,
    e^{i\omega t-i\mathbf k\cdot\mathbf x}
    G^R_{EE,ij}(t,\mathbf x).
\end{aligned}
    \label{eq:sources:fourier}
\end{equation}
The same definition applies to $G^R_{BB,ij}$ with electric fields and sources replaced by magnetic ones, although we will not need it here. We set the microscopic light speed in vacuum to one, $c=1$. For a tempered retarded response, microcausality requires every Cartesian component to be analytic in the open domain
\begin{equation}
    \operatorname{Im}\omega>
    \lvert\operatorname{Im}\mathbf k\rvert.
    \label{eq:sources:tube}
\end{equation}
Equivalently, singularities must lie at
$\operatorname{Im}\omega\leq\lvert\operatorname{Im}\mathbf k\rvert$
(see \cite{CarrilloGonzalez:2022fwg,Heller:2022ejw,Heller:2023jtd,Creminelli:2025rxj,Hui:2025aja,Creminelli:2026bgb,Pajer:2026qtt} for recent results on the implications of this bound).
We use analyticity as a necessary condition, applied within the frequency and momentum range controlled by the effective theory. In particular, at any fixed $\operatorname{Im}\omega>0$, the response must be analytic in $\mathbf k$ near $\mathbf k=0$.

In an isotropic, parity-invariant state, the longitudinal and transverse projectors are $P^L_{ij}=k_i k_j/k^2$ and $P^T_{ij}=\delta_{ij}-P^L_{ij}$, where $k^2=\mathbf k\cdot\mathbf k$, without complex conjugation. We write
\begin{equation}
    G^R_{EE,ij}(\omega,\mathbf k)
    =G_L P^L_{ij}+G_T P^T_{ij}
    =G_T\delta_{ij}+(G_L-G_T)\frac{k_i k_j}{k^2}.
    \label{eq:sources:decomposition}
\end{equation}
Here $G_T$ and $G_L$ depend on $\omega$ and $k^2$. Analyticity of the full tensor requires 
\begin{equation}
    G_T
    \quad\hbox{and}\quad
    \frac{G_L-G_T}{k^2}
    \quad\hbox{to be analytic near }k^2=0
    \quad(\operatorname{Im}\omega>0).
    \label{eq:sources:analyticity}
\end{equation}
Thus $G_L$ and $G_T$ must coincide at zero momentum, and their difference must be divisible by $k^2$. This condition concerns the full retarded Green function, including its possible contact terms. This contains more information than, say, just the location of its poles, as given by the dispersion relations. The microcausality constraint in \eqref{eq:sources:analyticity} has been used many times in the literature to constrain a variety of systems including a charged gas (see eq.~(1.6), (2.5) and (2.6) \cite{lindhard1954properties}), thermal field theory (see Eq.~(11) of \cite{Henning:1995ft}), holographic quasinormal modes (see Eq.~(2.18) in \cite{Kovtun:2005ev}), and quantum critical transport (see Eq.~(1.6) of \cite{Herzog:2007ij}). A recent derivation in the spirit of this section was presented in Sec.~4 of \cite{Creminelli:2024lhd}. The time momentum representation was discussed in \cite{Hui:2025aja} and its implications were crucially leveraged in \cite{Cheung:2026wrz}.

\paragraph{Electric response of the deformed theory.}
We apply this test to the free theory \eqref{eq:action_EM} around vanishing electromagnetic fields. Reinstating positive permittivity $\epsilon$ and permeability $\mu =1/(\epsilon  c_T^2)$, the deterministic action is
\begin{equation}
    S_{\rm def}^{(1)}
    =\int d^4x\,
    \epsilon\left[
        - \tilde{f}_{0i}E_i
        -\frac{c_T^2}{2 }\tilde{f}_{ij}F_{ij}
    \right].
    \label{eq:sources:free-action}
\end{equation}

Here $\ct$ is the propagation speed in the medium; relativistic causality requires $\ct\leq1$. From \eqref{eq:sources:inherited} and assuming no magnetic source, variation with respect to the advanced fields gives the deterministic equations of motion
\begin{align}
    \nabla\cdot(\epsilon\mathbf E+\mathbf J_{E,r})&=0,
    \\
    \epsilon(\partial_t+\gamma)\mathbf E
    -\epsilon  c_T^2\nabla\times\mathbf B
    &=-\partial_t\mathbf J_{E,r}-\gamma\mathbf J_{E,r,L}.
    \label{eq:sources:sourced-evolution}
\end{align}
These equations are compatible with one another and with Faraday's law. A potential issue with microcausality is already visible in the last term of Amp\'ere's law, which contains the non-local longitudinal projector. To be more precise, we can take the time derivative of this second equation, use Faraday's law and the above sourced Gauss's law to solve for $\mathbf{E}$. Varying with respect to the electric source as prescribed in \eqref{eq:sources:fourier} we find
\begin{equation}
\begin{aligned}
    G^R_{EE,ij}(\omega,\mathbf k)
    &=\frac{\omega^2}
    {\epsilon(\cts k^2-\omega^2-i\gamma\omega)}
    \left(\delta_{ij}-\frac{k_i k_j}{k^2}\right)
    -\frac{1}{\epsilon}\frac{k_i k_j}{k^2},
    \\
    G_T&=\frac{\omega^2}
    {\epsilon(\cts k^2-\omega^2-i\gamma\omega)},
    \qquad G_L=-\frac{1}{\epsilon}.
\end{aligned}
    \label{eq:sources:electric-response}
\end{equation}
The longitudinal response $G_L$, which contains no independent longitudinal mode, could have been derived directly from Gauss's constraint, which can be re-written as $E_L=-J_{E,r,L}/\epsilon$. Nevertheless,
\begin{equation}
    G_L-G_T
    =\frac{i\gamma\omega-\cts k^2}
    {\epsilon(\cts k^2-\omega^2-i\gamma\omega)}
    \underset{k\to0}{\longrightarrow}
    -\frac{\gamma}{\epsilon(\gamma-i\omega)}\neq0.
    \label{eq:sources:mismatch}
\end{equation}
The fact that the inverse Laplacian does not cancel between $G_L$ and $G_T$ means that the zero-momentum limit of $G_{EE,ij}^R$ is direction dependent, hence not analytic and in violation of \eqref{eq:sources:analyticity}. This obstruction occurs at arbitrarily small momentum and at fixed $\operatorname{Im}\omega>0$ within the effective description. The resulting response to a general source $J_{E,r}$ is therefore incompatible with relativistic causality. Note also that this problem disappears as $\gamma \to0$ where one recovers Maxwell's theory, whose response is microcausal.

The violation of causality for generic sources and $\gamma \neq 0$ is also visible in position space. Outside the light cone in the medium, the electric response can be computed exactly via contour integration\footnote{At $t=0$ there is also an instantaneous contribution that is the spatially local contact
$-\delta_{ij}\delta(t)\delta^3(\mathbf x)/\epsilon$.}
\begin{equation}
    G^R_{EE,ij}(t,\mathbf x)
    =\frac{\gamma e^{-\gamma t}}{4\pi\epsilon}
    \frac{3x_i x_j-r^2\delta_{ij}}{r^5},
    \qquad t>0,\quad r=|\mathbf x|>\ct t.
    \label{eq:sources:tail}
\end{equation}
A generic compact electric source therefore produces a dipolar tail at arbitrarily large distances. Note again that this tail outside the light cone vanishes for $\gamma=0$, recovering the Maxwell result.

\paragraph{Comparison with magnetic diffusion.}
For comparison, consider magnetic diffusion with the same sources as in \eqref{eq:sources:inherited}. Writing $\gamma=\sigma/\epsilon$, with conductivity $\sigma$ and charge susceptibility $\chi>0$, the leading response for $|\omega|,\ct |\mathbf k|\ll\gamma$ and $|k^2|\ll\chi/\epsilon$ is
\begin{equation}
\begin{aligned}
    G^R_{EE,ij}(\omega,\mathbf k)
    &=\frac{\omega^2\delta_{ij}
    +(i \cts \omega/\gamma)k_i k_j}
    {\epsilon(\cts k^2-i\gamma\omega)}
    -\frac{k_i k_j}{\chi},
    \\
    G_T&=\frac{\omega^2}{\epsilon(\cts k^2-i\gamma\omega)},
    \qquad
    G_L=\frac{i\omega}{\epsilon\gamma}-\frac{k^2}{\chi}.
\end{aligned}
    \label{eq:sources:diffusion-electric}
\end{equation}
The local source terms generated by eliminating the fast responses are essential. In particular,
\begin{equation}
    \frac{G_L-G_T}{k^2}
    =\frac{i \cts \omega}
    {\epsilon\gamma(\cts k^2-i\gamma\omega)}-\frac{1}{\chi}
    \label{eq:sources:diffusion-analyticity}
\end{equation}
is analytic near $k^2=0$ at fixed $\operatorname{Im}\omega>0$, as is $G_T$. This result is not obtained by simply dropping $\omega^2$ from the denominator of \eqref{eq:sources:electric-response}: that prescription retains $G_L=-1/\epsilon$ and its nonanalyticity.

For completeness we report also the magnetic response in the same magnetic-diffusion regime,
\begin{equation}
\begin{aligned}
    G^R_{BB,ij}(\omega,\mathbf k)
    &=G_L P^L_{ij}+G_T P^T_{ij}
    =\frac{k^2\delta_{ij}-k_i k_j}
    {\epsilon(\cts k^2-i\gamma\omega)},
    \\
    G_T&=\frac{k^2}{\epsilon(\cts k^2-i\gamma\omega)},
    \qquad G_L=0,
\end{aligned}
    \label{eq:sources:diffusion-magnetic}
\end{equation}
where $G_T$ and $G_L$ now denote the magnetic coefficients. This tensor also satisfies microcausality as in \eqref{eq:sources:analyticity}. Both the electric and magnetic responses have only the diffusion pole $\omega=-i(\cts /\gamma)k^2$, for which
$\operatorname{Im}\omega=(\cts /\gamma)(|\operatorname{Im}\mathbf k|^2-|\operatorname{Re}\mathbf k|^2)\leq|\operatorname{Im}\mathbf k|$ within the long-wavelength regime where magnetic diffusion is a good approximation. Magnetic diffusion therefore is microcausal as expected, \textit{within its domain of validity}\footnote{As it is well known, the diffusion equation itself is not an exactly microcausal theory \textit{at all scales}: extrapolating its pole to sufficiently large imaginary momentum violates the bound. In fact, no non-linear polynomial can be microcausal at all scales \cite{Heller:2022ejw}.}. 


\paragraph{Source restriction.}

Returning to the deformed theory, we can ask which local perturbations
give rise to a causal response. Focussing on electric sources
\begin{align}
    E_i
    = G_T J_{E,r}^i
    +(G_L-G_T)\frac{k_i k_j}{k^2} J_{E,r}^j\,.
\end{align}
The most general prescription of independent local sources for which the response is causal is
\begin{equation}
    \mathbf J_{E,r}
    =\nabla\eta+\nabla\times\boldsymbol\eta\,.
    \label{eq:sources:admissible}
\end{equation}
Here $\eta$ and $\boldsymbol\eta$ can be taken to be arbitrary,
independently specified, compactly supported functions. Microcausality
is understood with respect to these functions. This qualification is
essential and explain why this is indeed a restriction on the sources and not simply the usual Helmholtz decomposition of a generic $\mathbf J_{E,r}$, which generally involves an inverse Laplacian\footnote{For example, the pointlike source
$\mathbf J_{E,r}(x)=\mathbf e\,\delta^{(4)}(x)$,
with $\mathbf e$ a constant unit vector, does not belong
to this class. Indeed, taking the divergence of
\Eq{eq:sources:admissible} gives
\begin{align}
    \eta(\omega,\mathbf k)
    =-i\frac{\mathbf k\cdot\mathbf e}{k^2}
    \qquad\Longrightarrow\qquad
    \eta(t,\mathbf x)
    =\frac{\delta(t)}{4\pi}
    \frac{\mathbf e\cdot\mathbf x}{r^3}\,,
\end{align}
which is not compactly supported.}.

To see why \Eq{eq:sources:admissible} suffices, notice that
$k_jJ_{E,r}^j=ik^2\eta$. The inverse Laplacian therefore cancels and,
using $G_L=-1/\epsilon$, we find
\begin{align}
    \mathbf E(\omega,\mathbf k)
    =-\frac{i\mathbf k}{\epsilon}\,\eta
    +iG_T\,\mathbf k\times\boldsymbol\eta\,.
\end{align}
The second term propagates according to the damped wave equation
with speed $c_T$. The first is local in both space and time:
\begin{align}
    \left.\mathbf E(x)\right|_{\boldsymbol\eta=0}
    &=-\frac{1}{\epsilon}\nabla\eta(x)\,,
    &
    \frac{\delta\langle E_i(x)\rangle}{\delta\eta(y)}
    &=-\frac{1}{\epsilon}\partial_{x^i}\delta^{(4)}(x-y)\,.
    \label{eq:sources:gradient-contact}
\end{align}
The longitudinal electric field follows the source $\eta$ and carries no independent initial data. In other words, the response turns off as soon as the source does and therefore is compatible with microcausality. Note this is true only in \textit{linear} response.

The same result has a simple interpretation at the level of the action.
Using $\nabla\cdot\mathbf E_a=-\partial_i\tilde f_{0i}$ and
$\nabla\times\mathbf E_a=-\partial_t\mathbf B_a$, we can integrate
\Eq{eq:sources:inherited} by parts and reinstate the magnetic sources
to obtain
\begin{equation}
    S_{\rm src}=\int d^4x\,\left[
        \mathbf J_{E,a}\cdot\mathbf E
        +\eta\,\partial_i\tilde f_{0i}
        +\mathbf J_{B,a}\cdot\mathbf B
        +(\mathbf J_{B,r}+\partial_t\boldsymbol\eta)\cdot\mathbf B_a
    \right]\,.
    \label{eq:sources:local}
\end{equation}
The curl contribution is therefore equivalent to a magnetic source.

\paragraph{Neutral sector.} It is useful to distinguish causal response we just discussed from preservation of the neutral sector. We can do so directly for the general deterministic
action \Eq{eq:S_det}. 
Varying the action \eqref{eq:sources:free-action} with sources in \eqref{eq:sources:local} with respect to $\tilde a_\mu$ therefore gives the sourced deterministic equations
\begin{equation}
    \begin{aligned}
        \nabla\cdot(\mathbf D+\nabla\eta)&=0\,,\\
        (\partial_t+\gamma)(\mathbf D+\nabla\eta)
        -\nabla\times\mathbf H
        &=-\nabla\times(\mathbf J_{B,r}+\partial_t\boldsymbol\eta)\,.
    \end{aligned}
    \label{eq:sources:nonlinear-neutral}
\end{equation}
where $\mathbf{D}$ and $\mathbf{H}$ were defined in \eqref{eq:sources:constitutive}. These are supplemented by the usal Bianchi identities
$\nabla\cdot\mathbf B=0$ and
$\partial_t\mathbf B+\nabla\times\mathbf E=0$.
Requiring that charge neutrality in the form $\nabla\cdot\mathbf D=0$ hold throughout gives
$\nabla^2\eta=0$. For compactly supported $\eta$ this implies $\eta=0$,
leaving the transverse electric sources and the unrestricted magnetic sources.

Beyond linear order, $\nabla\cdot\mathbf D=0$ need not imply
$\mathbf E_L=0$, and the response to $\eta$ need no longer be a pure
contact term. We have not proven that the \textit{nonlinear} response to $\eta$ remains microcausal on a generic background. There is no restriction on the advanced sources
$\mathbf J_{E,a}$ and $\mathbf J_{B,a}$. These are set to zero after
differentiation and allow us to probe all components of the fields.
In the next section we ask which of these perturbations preserve
pointwise charge neutrality in the parent theory.


\section{Top-down: charge diffusion and its neutral sector}\label{sec:top-down}

In \Sec{sec:bottom_up}, we constructed from the bottom-up a local non-linear dissipative theory for the two polarization of the photon in an Ohmic medium. We showed that the source-less dynamics is consistent at any order in the fields and derivatives. We stressed that the source-less action is only manifestly local if one performs a change of advanced variables, leading to a deformed advanced gauge transformation \eqref{eq:sdef_adv_gauge}. The same field-redefinition however makes the coupling to longitudinal sources non-local and as a result the theory violates microcausality for generic sources. This displays the incompatibility for $\gamma >0$ between microcausality and the absence of a dynamical longitudinal sector. To keep the theory microcausal it is sufficient to restrict divergence-less electric sources.

In this section, we take a top-down perspective and derive our bottom up theory from a parent theory  containing the electromagnetic field as well as the additional longitudinal mode of charge density. We find that there is no dynamical regime where the longitudinal mode can be gapped while retaining both electromagnetic modes. Instead, the bottom up theory from Sec. \ref{sec:bottom_up} can be derived from the parent theory as a consistent truncation to the neutral sector (see \Sec{subsec:td2}). 

In \Sec{subsec:td3} we remind the reader that consistent truncations are much more fragile than EFTs. In our case, shortcomings include the absence of radiative stability and the incompatibility of the bottom-up theory with dynamical KMS symmetry of the parent theory.

Our main result here is whenever a given CGL theory allows for a consistent truncation to the neutral sector that truncation takes the form of the bottom-up theory we constructed in the previous section. We prove this for the deterministic and noise sector to leading order in derivatives and conjecture it to be valid in general.


\subsection{Crossley-Glorioso-Liu theory}\label{subsec:td1}

Let us consider a charged medium, where we assume that the low energy dynamics is purely described by charge diffusion. A local Schwinger-Keldysh Effective field theory description of this theory was developed by Crossley, Glorioso and Liu in \cite{Crossley:2015evo}.
Such EFT takes the form
\begin{equation}
\begin{aligned}
    Z[A_r\,;\,A_a] &=
    \int \mathcal{D}\varphi_r\,\mathcal{D}\varphi_a\,
    e^{\,i S_{\mathrm{global}\,U(1)}[b_r\,;\,b_a]}\,,
    \qquad
    b_{s\mu} \equiv A_{s\mu} + \partial_\mu \varphi_s\,,
    \qquad
    s=r\ \text{or}\ a \,,
\end{aligned}
\end{equation}
where, in the notations introduced above, $A_{r\mu} \equiv A_\mu$ and $A_{a\mu} \equiv a_\mu$, and we introduce for convenience $\mu_r\equiv b_{r0}$. $A_{s\mu}$ are non-dynamical background gauge fields, coupled to the U(1) current $J^\mu_s$ associated to the charge of the medium. They are used to source the scalar mode $\varphi_s$. Formally, the field $\varphi_a$ can be interpreted as the Goldstone mode associated to the strong-to-weak symmetry breaking of the global $U(1)$ symmetry by the state of the medium \cite{Lessa:2024gcw, Firat:2025upx}, and $\left.\mu_r\right|_{A_0=0}=\partial_t\varphi_r$ the associated chemical potential fluctuations in the medium \cite{Akyuz:2023lsm, Akyuz:2025bco, Esposito:2026diu}. As argued by Crossley, Glorioso and Liu \cite{Crossley:2015evo}, one should impose the following redundancy:
\begin{equation}
    b_{r0} \to b_{r0}\,,
\qquad
b_{ri} \to b_{ri} + \partial_i \lambda(\mathbf x)\,
\quad \textnormal{with} \quad \partial_t \lambda= 0\,,
\end{equation}
to obtain the desired diffusive behaviour. This forces the action to depend solely on the physical chemical potential fluctuations $\mu_r$. For a more pedagogical introduction and additional details on this construction, see the reviews \cite{Liu:2018kfw, Esposito:2026diu}.

One can quite easily extend this formalism to describe photons interacting with a charged medium by making the gauge field dynamical \cite{Landry:2022nog}.
After imposing the standard unitarity constraints in \Eqs{eq:neq_1}--\eqref{eq:neq_3}, one obtains at quadratic order the EFT
\begin{align} \label{eq: action CGL}
S = \int d^4x\,\Big[
    &\epsilon\, f_{0i}F_{0i}
    - \frac{\zeta}{2}\,f_{ij}F_{ij}
    + \chi\,\mu_r b_{a0} - \sigma\, b_{ai} F_{0i}
    - \sigma_2\, b_{ai} \partial_i\mu_r  
    + i \mathcal{N}\, b_{ai}b_{ai}
\Big]\,,
\end{align}
where $\mathcal{N}\geq 0$ and we used the undeformed advanced field strength $ f_{\mu\nu}\equiv\partial_\mu a_\nu-\partial_\nu a_\mu$. $\zeta=\epsilon  c_T^2$ is the inverse of the magnetic permeability.

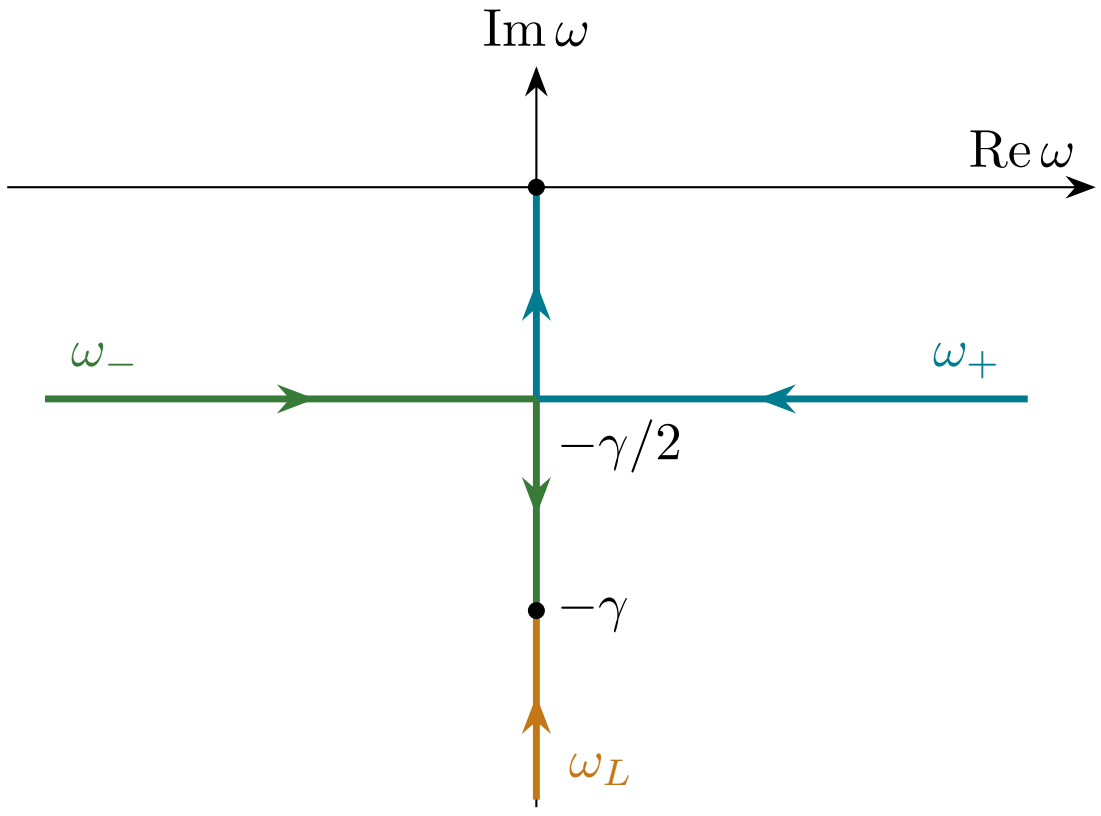
\begin{figure}[tb]
    \centering
    \begin{tikzpicture}[
        x=1cm, y=1cm,
        font=\small,
        axis/.style={thin, -{Stealth[length=2mm]}},
        branch/.style={
            line width=1.3pt,
            postaction={decorate},
            decoration={
                markings,
                mark=at position 0.55 with {\arrow{Stealth[length=2.5mm]}}
            }
        }
    ]
        \definecolor{pluscolor}{HTML}{007C91}
        \definecolor{minuscolor}{HTML}{387A38}
        \definecolor{longcolor}{HTML}{C47716}

        \coordinate (origin)    at (0,0);
        \coordinate (collision) at (0,-1.4);  
        \coordinate (gapped)    at (0,-2.8);  

        \draw[axis] (-3.5,0) -- (3.7,0)
            node[above left] {$\operatorname{Re}\omega$};
        \draw[axis] (0,-4.1) -- (0,0.8)
            node[above] {$\operatorname{Im}\omega$};

        \draw[branch, pluscolor]  (3.25,-1.4) -- (collision);
        \draw[branch, pluscolor]  (collision) -- (origin);
        \draw[branch, minuscolor] (-3.25,-1.4) -- (collision);
        \draw[branch, minuscolor] (collision) -- (gapped);

        \draw[branch, longcolor] (0,-4.05) -- (gapped);

        \node[above, pluscolor]  at ( 2.85,-1.4) {$\omega_+$};
        \node[above, minuscolor] at (-2.85,-1.4) {$\omega_-$};
        \node[right, longcolor]  at (0.08,-3.85) {$\omega_L$};

        \fill (origin) circle (1.6pt);
        \fill (gapped) circle (1.6pt);
        \node[below right] at (collision) {$-\gamma/2$};
        \node[right]       at (gapped)    {$-\gamma$};
    \end{tikzpicture}
    \caption{Pole trajectories of Eq.~\eqref{eq:cgl-dispersion} in the
    complex $\omega$-plane. Arrows indicate decreasing $k=|\mathbf k|$.
    The transverse poles meet at $\omega=-i\gamma/2$ when
    $k=\gamma/2 \, \sqrt{\epsilon/\zeta}$. At $k=0$, $\omega_+=0$ and
    $\omega_-=\omega_L=-i\gamma$. }
    \label{fig:cgl-pole-trajectories}
\end{figure}

This EFT describes three modes. Solving the equations of motion, one obtains
\begin{equation}\label{eq:cgl-dispersion}
    \omega_L = -i \left( \frac{\sigma}{\epsilon} + \frac{\sigma_2}{\chi} k^2 \right)
    \qquad \omega_\pm = -\frac{i \sigma}{2 \epsilon} \pm \sqrt{\frac{\zeta}{\epsilon} k^2- \frac{\sigma^2}{4 \epsilon^2}}\,.
\end{equation}
We plot these dispersion relations in \Fig{fig:cgl-pole-trajectories}. We see that the spectrum is made of one gapless and one gapped transverse mode, reproducing \Eq{eq:dispersion}. 
There is however an additional purely imaginary longitudinal mode. Setting the gauge fields to zero, this mode simply describes charge diffusion in the medium \cite{Crossley:2015evo}. With dynamical gauge fields, that mode acquires an additional Debye screening $m_D^2 = \chi/ \epsilon$ \cite{Landry:2022nog}. 

\paragraph{Transverse sector and deformed advanced gauge symmetry.} To see that the transverse, linear in $a$-field sector of the action is the same as the one derived in Sec. \ref{sec:bottom_up}, one can integrate out the fields $\mu_r$ and $\varphi_a$. This step is trivial, as the action is quadratic. The result is
\begin{align}
S_{\perp} &= \int d^4x\,\left[
    \epsilon\, f_{0i}F_{0i}
    - \frac{\zeta}{2}\, f_{ij}F_{ij}
    - \sigma\, a_i\left(\delta_{ij} - \frac{\partial_i\partial_j}{\nabla^2}\right) F_{0j}
\right]\,.
\end{align}
where we recognize the transverse projector $\left(\delta_{ij} - \frac{\partial_i\partial_j}{\nabla^2}\right)$. This action looks non-local, but as one can see directly from the dispersion relation, this is an artefact of the choice of variables.
We use the advanced-field notation of \Sec{sec:bottom_up}, with
$a_\mu$ the ordinary advanced potential and $\tilde a_\mu$ the
deformed one and introduce $\gamma=\sigma/\epsilon$. We observe that in the CGL action, the two potentials are related by
\begin{align}
    \tilde a_0 &=  a_0+\gamma\varphi_a
    & \tilde a_i &=  a_i\,.
\end{align}
Since $b_{ai}= a_i+\partial_i\varphi_a$, the deformed field
strength of \Eq{eq:deformedsym} obeys
\begin{align}
    \tilde f_{0i} &= (\partial_t-\gamma)\tilde a_i-\partial_i \tilde a_0
            =  f_{0i}-\gamma b_{ai}
    & \tilde f_{ij} &=  f_{ij}\,.
\end{align}
The electric and Ohmic terms in \eqref{eq: action CGL} therefore combine as
\begin{align}
    \epsilon\, f_{0i}F_{0i}
    -b_{ai}\bigl(\sigma F_{0i}+ \sigma_2 \partial_i\mu_r\bigr)
    &= \epsilon\,\tilde f_{0i}F_{0i}
       -\sigma_2\,b_{ai}\partial_i\mu_r\,.
\end{align}
Integrating the last term by parts gives
\begin{align}
    S &= S_{\rm def}^{(1)}+\int d^4x\,\Big[
        \mu_r\bigl(\chi b_{a0}+\sigma_2\partial_i b_{ai}\bigr)
         +i \mathcal{N}\,b_{ai}b_{ai}
    \Big]\,,
    \label{eq:rewritten}
\end{align}
with 
\begin{align}
    S_{\rm def}^{(1)}
    &=\int d^4x\,\left[
        \epsilon\,\tilde f_{0i}F_{0i}
        -\frac{\zeta}{2}\,\tilde f_{ij}F_{ij}
    \right]\,.
    \label{eq:Sdef}
\end{align}
In the deterministic neutral sector, $\mu_r=0$ at linear order.
The remaining deterministic action $S_{\rm def}^{(1)}$ then reproduces \Eq{eq:action_EM} , up to the overall normalisation $\epsilon$, with $\cts = \zeta / \epsilon$.

Let us pause here for a second to discuss what we gain and what we lose from this redefinition.
The \textit{cost} of this change of variable is that ordinary advanced gauge transformation
$\delta a_0=\partial_t\alpha_a$,
$\delta a_i=\partial_i\alpha_a$ and $\delta\varphi_a=-\alpha_a$
now acts as
\begin{equation}
 \delta \tilde a_0=(\partial_t-\gamma)\alpha_a
 \qquad\delta \tilde a_i=\partial_i\alpha_a\, .
 \label{eq:deformed}
\end{equation}
Both $\tilde f_{\mu\nu}$ and $b_{a\mu}$ are invariant. Thus, as was already understood in \Sec{sec:bottom_up}, the deformed
redundancy is simply a consequence of a field redefinition. Ordinary retarded gauge invariance is unchanged.
After the redefinition, the only term in the deterministic action
that depends on $\varphi_a$ at fixed $\tilde a_\mu$ is
$\mu_r(\chi b_{a0}+\sigma_2\partial_i b_{ai})$. This term vanishes in
the linear neutral sector, where $\mu_r=0$, leaving a local
deterministic action written entirely in terms of $A_\mu$ and $\tilde a_\mu$.
As can be however seen immediatly this is not true at the level of noise terms. The change of variable also makes the KMS transformation not very transparent. These two facts show that the benefit from doing such change of variable are quite mitigated when the photon is coupled to a thermal medium, in the hydrodynamical regime. We will come back to these points in \Sec{subsec:td3}.

\paragraph{Lack of local EFT realisation.}

The gap of the transverse and longitudinal mode is of the same order, set by $\sigma/\epsilon$. This is a trivial consequence of the isotropy of the medium. Hence, once one introduces interactions, for example of the form $\epsilon'\mu_r f_{0i}F_{0i}$ by introducing a mild dependence $\epsilon(\mu_r)$ to $\epsilon f_{0i}F_{0i}$, there exists no kinematic regime where one can integrate out the longitudinal mode and obtain a local EFT for the two transverse modes of the photon only. The only meaningful non-trivial low energy limit is the theory of magnetic diffusion, where both the longitudinal mode and the gapped transverse mode have been integrated out \cite{Landry:2022nog}. In \Fig{fig:cgl-pole-trajectories}, magnetic diffusion is understood as the EFT around the origin, with a parametric gap to $\omega_-$ and $\omega_L$, leading to the diffusive regime $\omega \ll \gamma$. This theory describes one gapless transverse mode valid at energies below $\sigma/\epsilon$ and can also be recovered from the deformed advanced symmetry construction, as seen in \Sec{subsec:MD}. Beyond $\sigma/\epsilon$, it then seems that the construction of \Sec{sec:bottom_up} cannot be seen as the low energy limit of the EFT of light interacting with a thermal isotropic charged medium where the longitudinal sector has been integrated out.

The absence of a separation of scales becomes particularly
transparent once interactions are included. Indeed, while the
transverse and longitudinal sectors decouple at the linear level,
nonlinear interactions generally couple them. Integrating out the
longitudinal mode then generates nonlocal interactions among the
transverse polarizations. We illustrate this explicitly at tree level,
restricting ourselves to the deterministic sector. The additional
constraints arising from thermal fluctuations will be discussed
in \Sec{subsec:td3}.

Consider the cubic extension of the theory of charge diffusion
constructed in Sec.~IV.B and App.~D of CGL~\cite{Crossley:2015evo}.
For simplicity, we retain only the nonlinearities arising from
the dependence of the electromagnetic constitutive coefficients
on the local chemical potential,
\begin{align}
    \epsilon(\mu_r)
    &=\epsilon+\epsilon'\mu_r+\mathcal O(\mu_r^2)\,,
    \qquad
    \zeta(\mu_r)
    =\zeta+\zeta'\mu_r+\mathcal O(\mu_r^2)\,.
\end{align}
We keep $\chi$, $\sigma$, and $\sigma_2$ constant
and set independent nonlinear transport coefficients to zero. 
To construct the corresponding cubic interactions, consider the
non-dissipative electromagnetic Lagrangian
\begin{align}
    \mathcal L_{\rm em}
    =\frac{\epsilon(\mu)}{2}\,F_{0i}F_{0i}
    -\frac{\zeta(\mu)}{4}\,F_{ij}F_{ij}\,.
\end{align}
We double this contribution on the Schwinger--Keldysh contour,
with $\mu_\pm=\mu_r\pm b_{a0}/2$ and
$F_{\mu\nu}^{\pm}=F_{\mu\nu}\pm f_{\mu\nu}/2$.
Expanding $\mathcal L_{\rm em}^{+}-\mathcal L_{\rm em}^{-}$
to first order in the advanced fields and up to cubic order
in the fields, and retaining the remaining deterministic terms
of \Eq{eq: action CGL}, we obtain
\begin{align}
    S_{\rm det}=\int d^4x\,\bigg\{&
        \epsilon\,f_{0i}F_{0i}
        -\frac{\zeta}{2}\,f_{ij}F_{ij}
        +\chi\,b_{a0}\mu_r
        -b_{ai}
        \bigl(\sigma_2\partial_i\mu_r+\sigma F_{0i}\bigr)
        \nonumber\\
    &+\epsilon'\left(
        \mu_r\,f_{0i}F_{0i}
        +\frac12\,b_{a0}F_{0i}F_{0i}
        \right)
        -\frac{\zeta'}{2}\left(
        \mu_r\,f_{ij}F_{ij}
        +\frac12\,b_{a0}F_{ij}F_{ij}
        \right)
    \bigg\}\,.
    \label{eq:cgl-cubic-parent}
\end{align}
The terms proportional to $\mu_r$ describe the dependence of
the electromagnetic response on the chemical potential.
The same coefficients determine the electromagnetic contribution
to the charge density through the terms proportional to $b_{a0}$.

We now integrate out the longitudinal sector at tree level.
Working in Coulomb gauge,
$\partial_i A_i=\partial_i a_i=0$, we decompose
\begin{align}
    F_{0i}&=F_{0i}^{T}-\partial_i A_0\,,
    \qquad
    f_{0i}=f_{0i}^{T}-\partial_i a_0\,,
    \qquad
    b_{ai}=a_i+\partial_i\varphi_a\,,
\end{align}
where $F_{0i}^{T}=\partial_t A_i$ and
$f_{0i}^{T}=\partial_t a_i$.
The quadratic action splits into independent transverse and
longitudinal contributions. At cubic order, however, the two
sectors interact. We can therefore organise
\Eq{eq:cgl-cubic-parent} according to the number of transverse
and longitudinal fields as
\begin{align}
    S_{\rm det}
    =S_T^{(2)}+S_L^{(2)}
    +S_{LTT}^{(3)}+S_{LLT}^{(3)}+S_{LLL}^{(3)}\,.
\end{align}
In the absence of independent longitudinal excitations, the
interactions in $S_{LTT}^{(3)}$ source longitudinal fields at
second order in the transverse fields. Substituting their
solutions back into the action thus generates quartic
interactions among the transverse photons. Since the terms
$S_{LLT}^{(3)}$ and $S_{LLL}^{(3)}$ contribute only at fifth
and sixth order, respectively, it suffices to integrate out
the longitudinal fields in
\begin{align}
    S_L^{(2)}+S_{LTT}^{(3)}
    =\int d^4x\,\bigg\{&
        \epsilon\,\partial_i a_0\,\partial_i A_0
        +\chi\,b_{a0}\mu_r
        -\partial_i\varphi_a\,
        \partial_i(\sigma_2 \mu_r- \sigma A_0)
        \nonumber\\
    &+b_{a0}\left(
        \frac{\epsilon'}{2}\,F_{0i}^{T}F_{0i}^{T}
        -\frac{\zeta'}{4}\,F_{ij}F_{ij}
        \right)
        +\mu_r\left(
        \epsilon'\,f_{0i}^{T}F_{0i}^{T}
        -\frac{\zeta'}{2}\,f_{ij}F_{ij}
        \right)
    \bigg\}\,.
    \label{eq:cgl-longitudinal-exchange}
\end{align}

Integrating out $A_0$ imposes
\begin{align}
    \nabla^2\bigl(\epsilon a_0+\sigma\varphi_a\bigr)=0\,,
\end{align}
so that, for fields vanishing at spatial infinity,
\begin{align}
    a_0=-\gamma\varphi_a\,,
    \qquad
    b_{a0}=(\partial_t-\gamma)\varphi_a\,,
    \qquad
    \gamma=\frac{\sigma}{\epsilon}\,.
\end{align}
Similarly, integrating out $\mu_r$ gives
\begin{align}
    \chi b_{a0}+\sigma_2\nabla^2\varphi_a
    =-\epsilon'\,f_{0i}^{T}F_{0i}^{T}
     +\frac{\zeta'}{2}\,f_{ij}F_{ij}\,.
\end{align}
Combining these two constraints, we obtain
\begin{align}
    \varphi_a
    =-\frac{1}{\chi}\,
    \frac{1}{\partial_t-\gamma+D\nabla^2}
    \left(
        \epsilon'\,f_{0i}^{T}F_{0i}^{T}
        -\frac{\zeta'}{2}\,f_{ij}F_{ij}
    \right)\,,
    \qquad
    D_q=\frac{\sigma_2}{\chi}\,,
\end{align}
Here, the inverse differential operator denotes the advanced
Green's function of the longitudinal mode. Substituting this solution into
\Eq{eq:cgl-longitudinal-exchange} and integrating by parts,
we find the following quartic contribution to the transverse
effective action,
\begin{align}
    S_{\rm eff}^{(4)}
    =-\frac{1}{\chi}\int d^4x\,&
    \left(
        \epsilon'\,f_{0i}^{T}F_{0i}^{T}
        -\frac{\zeta'}{2}\,f_{ij}F_{ij}
    \right)
    \frac{\partial_t+\gamma}
         {\partial_t+\gamma-D_q\nabla^2}
    \left(
        \frac{\epsilon'}{2}\,F_{0j}^{T}F_{0j}^{T}
        -\frac{\zeta'}{4}\,F_{jk}F_{jk}
    \right)\,.
    \label{eq:cgl-quartic-effective}
\end{align}
Note that one could perform the same computation without gauge fixing and integrating out $A_0$. The result is more complicated but all the non-locality again appears only via the propagator of the longitudinal mode.

To distinguish the local and nonlocal contributions to
\Eq{eq:cgl-quartic-effective}, we write
\begin{align}
    \frac{\partial_t+\gamma}
         {\partial_t+\gamma-D_q\nabla^2}
    =
    1+\frac{D_q\nabla^2}
    {\partial_t+\gamma-D_q\nabla^2}\,.
\end{align}
The first term generates a local quartic interaction.
The second term retains the pole of the longitudinal mode,
\begin{align}
    \omega_L=-i\gamma-iD_qk^2\,.
\end{align}
This pole cannot be reproduced by a finite set of local
interaction vertices of the transverse theory. A derivative
expansion of the longitudinal propagator is controlled for
$|\omega|\ll\gamma$ and $Dk^2\ll\gamma$, a regime in which the
fast transverse branch must also be integrated out, leaving
the theory of magnetic diffusion discussed in \Sec{subsec:MD}.

Retaining both transverse branches therefore requires the
residue of the longitudinal pole to vanish if the resulting
transverse action is to remain local. 
More generally, additional nonlinear interactions may allow
cancellations among different contributions to the longitudinal
exchange. Such relations among the parent couplings do not
follow from low-energy power counting. In the next subsection,
we show how they can arise from the requirement that the
charge-neutral sector admit a consistent truncation.


\subsection{Consistent truncation to the neutral sector}\label{subsec:td2}

In \Sec{subsec:td1} we saw that integrating out the charge mode
generically leads to nonlocal interactions if we retain both transverse
branches. Can we instead choose initial data for which the electromagnetic
field never excites this mode? We will show that preserving neutrality
for arbitrary allowed initial data implies the deformed advanced gauge
symmetry of the bottom-up construction in \Sec{sec:bottom_up}.

\paragraph{What is a consistent truncation?}
A truncation is consistent if every solution of the reduced equations
solves the full equations upon assigning the discarded fields their
prescribed values. To see what can go wrong, consider two massless
scalar fields $\phi$ and $\chi$ with canonical kinetic terms. Suppose
we wish to set $\chi=0$. The two interactions
\begin{align}
    \mathcal L_{\rm int}=-g\chi\phi^2
    &\qquad\Longrightarrow\qquad \Box\chi=g\phi^2\,,
    \nonumber\\
    \mathcal L_{\rm int}=-\frac{\lambda}{2}\chi^2\phi^2
    &\qquad\Longrightarrow\qquad \Box\chi=\lambda\phi^2\chi
\end{align}
both vanish at $\chi=0$. Yet only the second preserves
$\chi=\dot\chi=0$ for arbitrary initial data for $\phi$. In the first
case the discarded equation would require $\phi=0$ as well. We require
that the truncation impose no additional constraints on the retained
initial data.

\paragraph{The deterministic parent theory.}
We now turn off external sources and leave the nonlinear couplings
unconstrained by dynamical KMS symmetry. To first order in the
advanced fields, the action in the CGL variables of \Sec{subsec:td1} reads
\begin{align}
    S_{\rm parent}^{(1)}
    =\int d^4x\,\Big[
        \mathbf E_a\cdot\mathbf D
        -\mathbf B_a\cdot\mathbf H
        +b_{a0}\rho+\mathbf b_a\cdot\mathbf J
    \Big]\,,
    \label{eq:neutral-parent}
\end{align}
where $\mathbf E_a=\nabla b_{a0}-\partial_t\mathbf b_a$ and
$\mathbf B_a=\nabla\times\mathbf b_a$. The constitutive relations
specify off-shell $\mathbf D$, $\mathbf H$, the mobile charge density $\rho$
and the current $\mathbf J$ in terms of the retarded fields
$\{\mathbf{E},\mathbf{B},\mu_r\}$.
Varying $a_0$, $\mathbf a$ and $\varphi_a$, respectively, gives
\begin{align}
    \nabla\cdot\mathbf D&=\rho\,,
    &\dot{\mathbf D}-\nabla\times\mathbf H&=-\mathbf J\,,
    &\dot\rho+\nabla\cdot\mathbf J&=0\,.
    \label{eq:neutral-parent-eom}
\end{align}
By neutrality we mean that $\rho$ vanishes everywhere at all times\footnote{We keep fixed the distinction between mobile charge and
polarization in the parent theory. Indeed, the replacements
$\mathbf D\to\mathbf D+\mathbf P$,
$\rho\to\rho+\nabla\cdot\mathbf P$ and
$\mathbf J\to\mathbf J-\dot{\mathbf P}$ leave
\Eq{eq:neutral-parent} invariant up to a boundary term, but change
which configurations we call neutral.}. We assume that $\rho(\mathbf E,\mathbf B,\mu_r)=0$ can be solved locally for $\mu_r(\mathbf E,\mathbf B)$ and that, on this
branch, $\mathbf E$ can be traded for $\mathbf D$ at fixed $\mathbf B$, so that neutrality gives us $\mu_r(\mathbf D,\mathbf B)$ and therefore 
\[
\left.\mathbf J(\mathbf E,\mathbf B,\mu_r)\right|_{\rho=0}
=\mathbf J(\mathbf D,\mathbf B).
\]
Note that neither $\mu_r$ nor the longitudinal electric field need vanish on
neutral solutions. Instead, it is $\mathbf D$ that must be transverse by Gauss's law.

As in \Eq{eq:S_det_expanded}, we keep all orders in the fields but
no additional derivatives in the constitutive relations that survive
the truncation. This allows a diffusion current $-D_q\nabla\rho$
in the parent, since it vanishes at $\rho=0$. A term proportional
to $\nabla\mu_r$, on the other hand, need not vanish.

\paragraph{Consistent truncation and deformed advanced gauge symmetry.} We are now ready to state the central theorem of this section. We denote by $S_{\rm n}$ the action restricted to the neutral truncation $\rho=0$. 

\medskip
\noindent\textbf{Theorem.}
\emph{Consider a homogeneous, stationary, isotropic and parity-invariant
medium in which the current on the neutral branch is a smooth
algebraic function $\mathbf J(\mathbf D,\mathbf B)$. Assume that
the initial value problem is well posed and that $\mathbf D$ and
$\mathbf B$ can be specified independently on a neutral initial slice,
subject only to $\nabla\cdot\mathbf D=\nabla\cdot\mathbf B=0$.
Then the following statements are equivalent:}
\begin{enumerate}
    \item[(i)] \emph{The truncation to $\rho=0$ is consistent.}
    \item[(ii)] \emph{The current satisfies $\mathbf J=\gamma\mathbf D$
    for some field-independent constant $\gamma$.}
    \item[(iii)] \emph{For some constant $\gamma$, $S_{\rm n}^{(1)}$ is invariant under}
    \begin{align}
        \delta b_{a0}=(\partial_t-\gamma)\beta\,,
        \qquad
        \delta b_{ai}=\partial_i\beta\,,
        \label{eq:neutral-b-symmetry}
    \end{align}
    \emph{where $\beta$ is an arbitrary function of spacetime.}
\end{enumerate}
\begin{proof}
$(\mathrm{i})\Rightarrow(\mathrm{ii})$. In this theorem and its proof we evaluate all constitutive quantities
at $\rho=0$. By the continuity equation, preserving neutrality requires
\begin{align}
    0=\nabla\cdot\mathbf J
    =\frac{\partial J_i}{\partial D_j}\,\partial_i D_j
     +\frac{\partial J_i}{\partial B_j}\,\partial_i B_j
    \label{eq:neutral-chain-rule}
\end{align}
for all allowed initial data. At fixed $\mathbf D$ and $\mathbf B$
at a point, we can choose $\partial_iD_j$ and $\partial_iB_j$ to be
any two traceless matrices, e.g.\ by taking the fields to be affine
near that point. Since the only matrices that are orthogonal to
all traceless matrices are multiples of the identity we conclude that
\begin{align}
    \frac{\partial J_i}{\partial D_j}=g\,\delta_{ij}\,,
    \qquad
    \frac{\partial J_i}{\partial B_j}=h\,\delta_{ij}\,.
    \label{eq:neutral-jacobians}
\end{align}
The off-diagonal equations imply that $J_i$ depends only on $D_i$
and $B_i$, with no sum over $i$. The diagonal equations then require
\begin{align}
    \frac{\partial J_1(D_1,B_1)}{\partial D_1}
    =\frac{\partial J_2(D_2,B_2)}{\partial D_2}
    =\frac{\partial J_3(D_3,B_3)}{\partial D_3}\,.
\end{align}
Since the three pairs of arguments $(D_i,B_i)$ for $i=1,2,3$ are different, $g$ must be constant.
The same argument applies to $h$. Integrating
\Eq{eq:neutral-jacobians} therefore gives
$\mathbf J=g\mathbf D+h\mathbf B$, where isotropy excludes
a constant vector. Moreover, parity invariance sets $h=0$ since $\mathbf B$ is a pseudovector. If the constitutive relations start linear, $\mathbf D=\epsilon\mathbf E+\dots$ and $\mathbf J=\sigma\mathbf E+\dots$, we find $\gamma=\sigma/\epsilon$, as in
\Sec{subsec:td1}. The key point is that nonlinearities cannot promote $\gamma$ to a function of the fields. Thus, requiring that the current be divergence-free on initial data
satisfying Gauss's law fixes its dependence on the fields even
\emph{off shell}.%
\footnote{With additional spatial derivatives the current can also
contain a curl, which can be absorbed into $\mathbf H$, or terms
proportional to $\nabla\cdot\mathbf D$ and its derivatives. The latter
vanish on neutral solutions but contribute to \Eq{eq:neutral-variation}.
Under suitable locality and regularity assumptions the argument can
be extended by allowing derivative-dependent redefinitions of the
advanced fields. We restrict the theorem to algebraic constitutive
relations.}

\smallskip
\noindent
$(\mathrm{ii})\Rightarrow(\mathrm{iii})$.
Under \Eq{eq:neutral-b-symmetry} we have
$\delta\mathbf E_a=-\gamma\nabla\beta$ and $\delta\mathbf B_a=0$.
Integrating by parts, we find
\begin{align}
    \delta S_{\rm n}^{(1)}
    =-\int d^4x\,\beta\,\nabla\cdot
        \big(\mathbf J-\gamma\mathbf D\big)\,.
    \label{eq:neutral-variation}
\end{align}
This vanishes off shell by (ii).

\smallskip
\noindent
$(\mathrm{iii})\Rightarrow(\mathrm{i})$.
Since $\beta$ is arbitrary, invariance implies off-shell
$\nabla\cdot\mathbf J\equiv\gamma\nabla\cdot\mathbf D$.
Taking the divergence of Amp\`ere's law on the neutral branch gives
\begin{align}
    (\partial_t+\gamma)\nabla\cdot\mathbf D=0\,.
\end{align}
Thus the spatial evolution preserves Gauss's law. On these solutions
$\nabla\cdot\mathbf J=0$, so the discarded charge equation holds
identically for $\rho=0$.
\end{proof}

\paragraph{Recovering the bottom-up action.}
The symmetry in \Eq{eq:neutral-b-symmetry} acts on $b_{a\mu}$, which
is itself invariant under the ordinary advanced gauge symmetry of the
parent theory. To make contact with the electromagnetic variables
of \Sec{sec:bottom_up}, recall the change of variables introduced in
\Sec{subsec:td1},
\begin{align}
    \tilde a_0=a_0+\gamma\varphi_a\,,
    \qquad \tilde a_i=a_i\,.
    \label{eq:neutral-advanced-fields}
\end{align}
The fields $b_{a\mu}$ and $\tilde a_\mu$ differ precisely by the
transformation in \Eq{eq:neutral-b-symmetry}:
\begin{align}
    b_{a0}=\tilde a_0+(\partial_t-\gamma)\varphi_a\,,
    \qquad b_{ai}=\tilde a_i+\partial_i\varphi_a\,.
\end{align}
The theorem therefore guarantees that $\varphi_a$ drops out of the
action without any gauge fixing. Using $\mathbf J=\gamma\mathbf D$
and the deformed field strength of \Eq{eq:deformedsym}, we obtain
\begin{align}
    S_{\rm n}^{(1)}
    &=\int d^4x\,\Big[
        (\mathbf E_a+\gamma\mathbf b_a)\cdot\mathbf D
        -\mathbf B_a\cdot\mathbf H\Big]
        \nonumber\\
    &=\int d^4x\,\Big[
        -\tilde f_{0i}D_i
        -(\nabla\times\tilde{\mathbf a})\cdot\mathbf H\Big]
    =-\frac12\int d^4x\,\tilde f_{\mu\nu}H^{\mu\nu}\,,
    \label{eq:neutral-bottom-up}
\end{align}
where $H^{0i}=D_i$ and $H^{ij}=\epsilon^{ijk}H_k$ as in \eqref{eq:DandH}. This is precisely
\Eq{eq:S_det}. The ordinary transformation
$\delta a_\mu=\partial_\mu\alpha_a$, $\delta\varphi_a=-\alpha_a$
induces $\delta\tilde a_0=(\partial_t-\gamma)\alpha_a$ and
$\delta\tilde a_i=\partial_i\alpha_a$, in agreement with
\Eq{eq:sdef_adv_gauge}.

One can also proceed in the opposite direction and construct a CGL theory whose consistent truncation gives any give deterministic bottom-up theory. Indeed given regular algebraic constitutive relations
$\mathbf D(\mathbf E,\mathbf B)$ and $\mathbf H(\mathbf E,\mathbf B)$
in \Eq{eq:neutral-bottom-up}, one possible deterministic parent is
obtained by keeping them independent of $\mu_r$ in
\Eq{eq:neutral-parent} and choosing $\rho=\chi\mu_r$ and
$\mathbf J=\gamma\mathbf D-D_q\nabla\rho$. The truncation fixes the current on the neutral branch but leaves considerable freedom in its dependence on the charge density and its associated evolution.


\paragraph{Explicit example.} Let's consider a very concrete example. We can now return to \Eq{eq:cgl-cubic-parent} and ask which interactions allow us to keep both $\epsilon'$ and $\zeta'$ nonzero.
For the polynomial action displayed there,
\begin{align}
    \rho&=\chi\mu_r+\frac12(\epsilon'E^2-\zeta'B^2)\,,
    &\mathbf J&=\sigma(\mathbf E-\nabla\mu_r)\,,
    \nonumber\\
    \mathbf D&=(\epsilon+\epsilon'\mu_r)\mathbf E\,,
    &\mathbf H&=(\zeta+\zeta'\mu_r)\mathbf B\,.
\end{align}
On the neutral branch $\mu_r=-(\epsilon'E^2-\zeta'B^2)/(2\chi)$.
Even at $\rho=0$ the current thus contains a gradient, whose
divergence sources charge at quadratic order in the electromagnetic
fields. This choice therefore does not admit a consistent truncation. However we can add selected terms to find a related theory that does. To make the current proportional
to $\mathbf D$ on the neutral truncation, we add
\begin{align}
    \Delta S^{(1)}
    =\int d^4x\,\mathbf b_a\cdot\left[
        \gamma\epsilon'\mu_r\mathbf E
        -\frac{\sigma}{2\chi}\nabla(\epsilon'E^2-\zeta'B^2)\right].
    \label{eq:neutral-cubic-tuning}
\end{align}
The two gradient terms now combine into $-\frac{\sigma}{\chi}\nabla\rho$, so that
\begin{align}
    \mathbf J=\gamma\mathbf D-\frac{\sigma}{\chi}\nabla\rho\,,
    \qquad
    (\partial_t+\gamma-\frac{\sigma}{\chi}\nabla^2)\rho=0\,.
\end{align}
The charge mode is still present in the parent theory but is no
longer sourced by the electromagnetic field, hence allowing for a consistent truncation. Substituting the neutral
value of $\mu_r$ in \Eq{eq:neutral-bottom-up} leaves the local quartic
interaction
\begin{align}
    \Delta S_{\rm n}^{(1)}
    =\frac{1}{2\chi}\int d^4x\,
        \left(\epsilon'E^2-\zeta'B^2\right)
        \left(\epsilon'\tilde f_{0i}E_i
        +\zeta'\mathbf B_a\cdot\mathbf B\right)\,,
    \label{eq:neutral-local-quartic}
\end{align}
with no longitudinal pole of the kind found in
\Eq{eq:cgl-quartic-effective}.

So far we have only focussed on the deterministic evolution to preserve neutrality. Below, we show that part of the stochastic contributions are also compatible with this consistent truncation. Later one, in \Sec{subsec:td3} we ask whether thermal fluctuations belong to this class and preserve the neutral sector, and whether the tuned relations among the
couplings of the parent theory are radiatively stable.


\paragraph{Noise compatible with the neutral sector.}

We will now show that consistent truncation to the charge neutral sector $\rho=0$ also imposes the deformed gauge transformation at the level of quadratic noise.

Before applying the consistent truncation $\rho=0$, the deterministic action was
\begin{equation}
S^{(1)}=\int d^4x\,\Big[\mathbf E_a\cdot\mathbf D+\mathbf B_a\cdot\mathbf H+b_{a0}\,\rho+b_{ai}\,J_i\Big],
\qquad
\mathbf J=\gamma\mathbf D+\mathbf J_\rho ,\quad \mathbf J_\rho\big|_{\rho=0}=0 .
\end{equation}
We can now add the most generic quadratic noise 
\begin{equation}
S^{(2)}=\frac i2\int d^4x\; b_{a\mu}\,\mathcal N^{\mu\nu}\,b_{a\nu}.
\end{equation}

Performing a Hubbard-Stratonovich transformations analogously to \eqref{eq:HS_trick} , we find
\begin{equation}
e^{-\frac12 b_{a\mu}\mathcal N^{\mu\nu}b_{a\nu}}\sim\int\mathcal D\xi_\mu\,
\exp\Big[-\frac12\,\xi_\mu\big(\mathcal N^{-1}\big)^{\mu\nu}\xi_\nu-i\,b_a^\mu\,\xi_\mu\Big].
\end{equation}
where $\xi^\mu$ is a Gaussian stochastic variable with variance $N^{\mu\nu}$. The associated equations of motion are
\begin{equation}
\nabla\cdot\mathbf D=\rho-\xi^0,\qquad
\dot{\mathbf D}+\nabla\times\mathbf H+\mathbf J=\boldsymbol\xi .
\end{equation}
Taking the divergence of the second, plugging the Gauss law, and using that $\mathbf J=\gamma\mathbf D+\mathbf J_\rho$, we get that
\begin{equation}
(\partial_t+\gamma)\rho+\nabla\cdot\mathbf J_\rho=(\partial_t+\gamma)\,\xi^0+\partial_i\xi_i .
\end{equation}
When imposing the truncation, the left hand side vanishes. For the truncation to be consistent, we therefore need the noise to respect the following constraint:
\begin{equation}\label{eq:noise_constraint_truncation}
(\partial_t+\gamma)\,\xi^0+\partial_i\xi_i=0
\quad\Longleftrightarrow\quad
\big(\partial_\mu+\gamma\delta^0_\mu\big)\mathcal N^{\mu\nu}=0 .
\end{equation}
The second equation can straightforwardly be obtained by multiplying the first equation by $\xi^\nu$ and taking the average.
Notice that this constraint on the noise is the same as the one obtained in \eqref{eq:noise_constraint}. This constraint was obtained by asking the gauge field $\tilde{a}^\mu$ to respect the modified gauge transformation. The same happens here for $b_a^\mu$. Indeed, when transforming $b_{a\mu}$ by a deformed gauge transformation,
\begin{equation}
\delta b_{a\mu}=\partial_\mu\alpha_a-\gamma\delta^0_\mu\alpha_a .
\end{equation}
The action is invariant
\begin{equation}
\delta S^{(2)}
=-i\!\int d^4x\;\alpha_a\big(\partial_\mu+\gamma\delta^0_\mu\big)\mathcal N^{\mu\nu}b_{a\nu}=0 ,
\end{equation}
where we used the constraint \eqref{eq:noise_constraint_truncation}.
Therefore, $\mathcal N^{\mu\nu}$ needs to be such that the action is invariant under the deformed gauge symmetry. Imposing locality, isotropy and parity, the only allowed structure thus are:
\begin{equation}
S^{(2)}=\frac i2\int d^4x\,\Big[\tilde f_{0i}\,n\,\tilde f_{0i}+\frac12\,\tilde f_{ij}\,c\,\tilde f_{ij}\Big],
\end{equation}
with $n$, $c$ scalar functions of $\partial_t$ and $\nabla^2$.

In principle, this proof can be generalized to the cases when $\mathcal{N}^{\mu\nu}$ depends on retarded fields, following the same steps. Due to some subtlety about the Hubbard-Stratonovich trick in this case, we chose not to do so in this work.


\subsection{Shortcomings: thermal noise and radiative stability}\label{subsec:td3}

In this subsection, we examine the effects of thermal fluctuations and
radiative corrections, showing that this consistent truncation is fragile. In \Sec{sec:sources}, we already showed that  the response of the reduced theory to generic longitudinal
driving is in tension with microcausality.  In this subsection, we additionally show that in a thermal Ohmic
medium, longitudinal noise sources charge fluctuations even
from neutral initial data, therefore breaking the consistent truncation. Moreover, radiative corrections can also generate
couplings that spoil closure in the absence of further protection.

\paragraph{Consequences of thermality.}
The assumption behind the CGL theory is well motivated when the background is in local thermal equilibrium, with a temperature $T$, assuming $\omega \ll T$: the non-hydrodynamical dynamical modes of the medium are expected to develop a thermal mass, ensuring the locality of the EFT.  Imposing thermality is done by imposing the dynamical Kubo-Martin-Schwinger symmetry \cite{Kubo:1957mj, Martin:1959jp}, which, at leading order in the inverse temperature, reads \cite{Crossley:2015evo}
\begin{align}
b_{r\mu}(x) &\to b_{r\mu}(\tilde x) \\
b_{a\mu}(x) &\to b_{a\mu}(\tilde x) + i\beta\,(\partial_t b_{r\mu})(\tilde x)
\qquad \tilde x \equiv -x\,.
\end{align}
This implies the standard form of the flucutation-dissipation relations $\mathcal{N} = i T \sigma$ and $\sigma_2 =\sigma$ in action \eqref{eq: action CGL}.

The Ohmic term controlled by $\sigma$ in the quadratic CGL action of \Sec{subsec:td1}
supplies the damping of the transverse electromagnetic modes.
The pair of terms is
\begin{align}
    S_{\rm Ohm}
    =\int d^4x\,\Big[
        -\sigma\,b_{ai}\bigl(\partial_i\mu_r+F_{0i}\bigr)
        +iT\sigma\,b_{ai}b_{ai}
    \Big]\,.
\end{align}
The local isotropic noise kernel is proportional to $\delta_{ij}$,
so it has longitudinal and transverse components. Introducing a
Gaussian random current $\boldsymbol\xi$ and using $E_i=-F_{0i}$ gives
\begin{align}
    \mathbf J&=\sigma\bigl(\mathbf E-\nabla\mu_r\bigr)
                  +\boldsymbol\xi
    \\
    \big\langle \xi_i(x)\,\xi_j(x')\big\rangle
        &=2T\sigma\,\delta_{ij}\,\delta^{(4)}(x-x')\,.
\end{align}
At linear order $\rho_r=\chi\mu_r$, where $\chi$ is the charge
susceptibility. Using Gauss's law and charge conservation gives
\begin{align}
    \bigl(\partial_t+\gamma-D_q\nabla^2\bigr)\rho_r
    &=-\nabla\cdot\boldsymbol\xi
    \qquad
    \gamma=\frac{\sigma}{\epsilon}
    \qquad
    D_q=\frac{\sigma}{\chi}\,.
    \label{eq:thermal-charge-noise}
\end{align}
The longitudinal noise therefore generates charge fluctuations even
from exactly neutral initial data. Its mean vanishes, but its variance
is nonzero, so neutrality of the ensemble mean is weaker than
neutrality in each realization. The transverse stochastic dynamics can
still be studied independently at quadratic order. A stochastic
theory that retains the same local Ohmic response and enforces exact
neutrality would have to suppress the longitudinal noise, departing
from the thermal fluctuation--dissipation relation. Away from thermal
equilibrium, it becomes less clear how the state of the medium and its typical scales support the fact that the noise can be treated as local and whether a derivative expansion is controlled. Hence, imposing to work with a consistent truncation forces us to consider non-thermal states for which the general description and universal features are still to be uncovered \cite{Berges:2025ccd}.

\paragraph{Radiative stability.}

Tunings which allow the neutral sector to emerge as a consistent truncation may be spoiled by radiative corrections.
To see how this
happens, consider the two interactions
\begin{align}
    S_{\rm int}
    =\int d^4x\,(\partial_i b_{ai})
      \bigl(\lambda_1\rho_r^2+\lambda_2\rho_r\mathbf B^2\bigr)\,.
    \label{eq:rad_stab_ct}
\end{align}
Both interactions are compatible with the classical truncation
because their contributions to the deterministic equations vanish
when $\rho_r=0$ everywhere. Charge fluctuations can nevertheless
run in a loop~\cite{Chen-Lin:2018kfl}. In the diagram below, the $\lambda_1$ vertex supplies
the external response leg and the $\lambda_2$ vertex supplies the
two external magnetic legs. A charge fluctuation correlator and a
charge response propagator connect the two vertices.

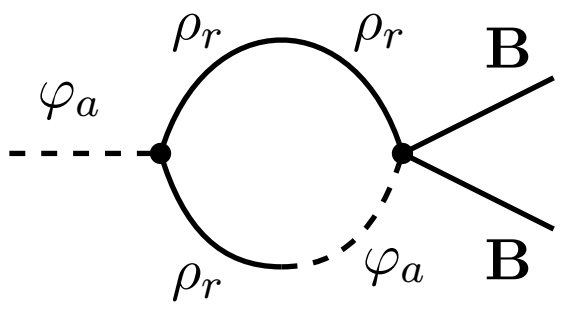
\begin{center}
    \begin{tikzpicture}[line width=1pt, scale=1.0, transform shape]
        \draw[dashed] (-1.8,0) -- (-0.8,0);
        \draw (0.8,0) -- (1.8,0.5);
        \draw (0.8,0) -- (1.8,-0.5);

        \draw (-0.8,0)
            .. controls (-0.5,1) and (0.5,1) .. (0.8,0);

        \draw (-0.8,0)
            .. controls (-0.65,-0.5) and (-0.4,-0.75) .. (0,-0.75);
        \draw[dashed] (0,-0.75)
            .. controls (0.4,-0.75) and (0.65,-0.5) .. (0.8,0);

        \fill (-0.8,0) circle (2pt);
        \fill (0.8,0) circle (2pt);

        \node at (-1.4,0.35) {$\varphi_a$};
        \node at (-0.55,0.8) {$\rho_r$};
        \node at (0.65,0.8) {$\rho_r$};
        \node at (-0.55,-0.85) {$\rho_r$};
        \node at (0.75,-0.75) {$\varphi_a$};
        \node at (1.5,0.7) {$\mathbf B$};
        \node at (1.5,-0.7) {$\mathbf B$};
    \end{tikzpicture}
\end{center}
At leading order in external frequency and momentum, the diagram
contributes to the local operator\footnote{Using the Gaussian charge
dynamics of \Eq{eq:thermal-charge-noise}, the displayed diagram
contributes to $g_B$ an amount proportional to
$\lambda_1\lambda_2 T\sigma
\int_{\rm shell}\frac{d^3q}{(2\pi)^3}
\frac{q^4}{(\gamma+D_q q^2)^2}$.
A complete thermal calculation also includes the dynamical KMS
partners of the two vertices.}
\begin{align}
    \Delta S_{\rm eff}
    =g_B\int d^4x\,(\partial_i b_{ai})\,\mathbf B^2\,.
    \label{eq:rad-stab-generated}
\end{align}
Since $b_{ai}= a_i+\partial_i\varphi_a$, this term contributes
to the charge equation even at $\rho_r=0$:
\begin{align}
    \left.
    \frac{\delta\Delta S_{\rm eff}}{\delta\varphi_a}
    \right|_{\mathrm{adv}=0\,;\,\rho_r=0}
    =g_B\,\nabla^2\mathbf B^2\,.
\end{align}
A spatially varying magnetic field can therefore generate charge
from neutral initial data. The gauge symmetry of the parent theory
allows the generated operator, so maintaining the neutral
truncation under loop corrections requires a tuning or an additional
symmetry. 
The same issue arises for consistent truncations more generally: classical consistency alone does not guarantee radiative stability.
In the two-scalar example of \Sec{subsec:td2}, a reflection
symmetry of the discarded scalar would for instance forbid terms linear in that
field, while still allowing its virtual fluctuations to renormalize
the dynamics of the retained scalar. The equivalent symmetry in the case of electromagnetism remains to be found. 

\paragraph{Scope of the neutral description.}
The deformed advanced gauge symmetry preserves the neutral Gauss
constraint in the deterministic equations of \Sec{sec:bottom_up}.
Its interpretation as a consistent truncation relies on the preservation of charge neutrality. Thermal Ohmic noise drives the
system out of that sector, and Wilsonian RG can generate operators
that spoil the classical closure. There is also a separate restriction
on external sources: as shown in \Sec{sec:sources}, the electric
response to a generic source with a longitudinal component has
support outside the light cone. Hence, despite the fact that a consistent truncation to the charge neutral sector can be made physically consistent, its systematic studies suffer flows that renders this construction fragile. 


\section{Conclusion}

Constructing an effective field theory in a medium requires
identifying which degrees of freedom carry its long-distance response we observe in our detectors
\cite{Esposito:2026diu}. 
The electromagnetic response of an Ohmic conductor display both
charge relaxation and magnetic diffusion
\cite{Crossley:2015evo,Hernandez:2017mch,Landry:2022nog}.
Here we asked whether a local non-linear theory can retain Ohmic damping while only propagating transverse photons.

Previous work identified a deformed advanced gauge symmetry in
the linear Schwinger--Keldysh theory of dissipative electromagnetism \cite{Salcedo:2024nex}. Here we showed that this deformed symmetry arises from a change of advanced variables that renders the source-less theory manifest local. Preserving deformed gauge invariance at the non-linear order is crucial as it ensures constraint equations are consistently propagated. In the IR this theory reduces to magnetic diffusion \cite{Landry:2022nog}, capturing terms to all order in the fields and derivatives. 

Separately, we discuss the implications of microcausality for spinning fields, which constrains the full retarded response (this constraint was previously derived in \cite{Creminelli:2024lhd}; see also \cite{Hui:2025aja,Cheung:2026wrz,Creminelli:2025rxj,Pajer:2026qtt})
. As shown in \Sec{sec:sources}, the response to generic longitudinal electric sources does not vanish outside the light cone. Divergence-free electric sources preserves the neutral sector and avoid this obstruction. A causal description of generic sources must then account for the longitudinal response. In an Ohmic conductor, as considered in \Sec{sec:top-down}, that response is supplied by the diffusive charge sector. 


The comparison with the theory of electromagnetism coupled to a charge diffusive mode \cite{Crossley:2015evo,Landry:2022nog} gives a physical interpretation of this construction as a consistent truncation to the
charge-neutral sector. The charge
relaxation mode and the fast transverse branch decay on the same
time scale at long wavelengths, in agreement with the microcausality constraints. A local low-energy expansion that
integrates out the former therefore also removes the latter, leaving the magnetic diffusion theory derived in \Sec{subsec:MD}. Keeping the full damped transverse dynamics is only possible for full theories whose interactions preserve charge neutrality. Within the full theory, we prove that Ohmic E\&M and its deformed gauge symmetry emerges whenever a consistent truncation to the charge-neutral sector exists.

The truncation however has some shortcomings. First, having a thermal Ohmic medium is incompatible with the truncation: the fluctuation-dissipation relation ties conductivity
to noise terms that generate local charge fluctuations
\cite{Crossley:2015evo}. Moreover, a consistent truncation requires a fine tuning that is not protected by symmetries. It is therefore spoiled by radiative corrections, as illustrated
by the one-loop example in \Sec{subsec:td3}. 

A possible extension of our work is to allow the observed system to exchange charge slowly with a large reservoir, as in the effective description of ajar systems \cite{Akyuz:2025bco}. A gauged realization would have to include the reservoir in the conserved total electric current. The question is whether this setup yields a controlled regime in which a
deformed advanced symmetry emerges, with a corresponding prescription for sources and fluctuations. The electromagnetic example also motivates a closer look at dissipative gravity \cite{Salcedo:2025ezu}. In particular, one can ask which modes of the medium that carry energy and momentum must be retained alongside the metric to describe general
sources. Testing the microcausality of physical response functions can help answer that question
\cite{Heller:2022ejw,Hui:2025aja,Creminelli:2025rxj,Pajer:2026qtt,Serantes:2026obz}.

\paragraph{Open E\&M beyond the Ohmic regime.} Once the Ohmic term $\gamma$ in \Eq{eq:AT_eom} is set to zero\footnote{This
coefficient is denoted $\Gamma$ in \cite{Salcedo:2024nex}.}, open
electromagnetism \cite{Salcedo:2024nex} describes the dissipative propagation of light in
an insulator. Dissipation then enters at higher order in derivatives, through terms such as $ k^2 \omega \mathbf{A}_T$ and $ \omega^3 \mathbf{A}_T$ in \Eq{eq:AT_eom}. 
The additional higher derivatives evade the obstruction found in \Sec{sec:sources} and allow the theory to respond to arbitrary sources in a way that is consistent with microcausality, within the regime of validity of the derivative expansion.

Similar Schwinger-Keldysh effective actions describing the dissipative propagation of photons with vanishing DC conductivity ($\gamma=0$ here) can be found in \cite{Yoshimura:2026dissipativePhotons, Kaplanek:2025moq}.  
A microscopic example is the Huttner--Barnett
dielectric \cite{HuttnerBarnett1992}.
One can also restrict the theory
\cite{Crossley:2015evo} by an enhanced shift symmetry that removes the uniform
charge susceptibility and the DC conductivity; the charge sector then features a gapped mode that can be integrated out, at low-energies, leaving a local theory of the
photon with higher-derivative dissipation. We leave its study to future work.

\paragraph{Note added.}
While completing this work, we became aware of the related
study by Christodoulidis and Ziogas~\cite{Christodoulidis:2026psz},
who investigate dissipative gauge theories and gravity in
thermal Ohmic environments. In the electromagnetic case, they
also identify the longitudinal charge-relaxation mode and show
that a local description involving only the electromagnetic
field cannot simultaneously maintain manifest gauge invariance
and dynamical KMS symmetry. Our results are complementary.
We identify an independent obstruction arising from
microcausality, which persists away from thermal equilibrium. 
We further show that theories describing electromagnetism in an Ohmic environment without accounting for the presence of an additional longitudinal mode are related to consistent truncation to the charge-neutral sector.

\paragraph{Acknowledgments.} We thank Santiago Ag\"u\'i Salcedo, Paolo Arcangeli, Perseas Christodoulidis and Riccardo Penco for the insightful discussions. We used Claude and ChatGPT Astra 6.2 to help with derivations, edits and proofreading of the manuscript. All results were independently verified and the authors take full responsibility. 
This work has been supported by STFC consolidated grants ST/P000673/1, ST/X000664/1, ST/Y509127/1 and ST/X001113/1, and the STFC DiRAC HPC grants ST/P002307/1, ST/R002452/1 and ST/R00689X/1. EF acknowledges support from the Simons Investigator Grant of David Tong. TC is supported by the HERMES project, funded by the France 2030 programme through the IdEx Université Paris Cité (ANR-18-IDEX-0001). 

\bibliographystyle{JHEP}
\bibliography{biblio}

\end{document}